\documentclass{article_saj}
\usepackage{graphicx,saj,multicol,subeqnarray,caption}
\usepackage{natbib}
\usepackage{float}
\usepackage{comment}
\usepackage{xcolor}
\usepackage{widetext}
\usepackage{url}
\usepackage{bm}
\usepackage{tikz} 
\usepackage{pifont} 
\usepackage{amsfonts}
\usepackage{amssymb}
\usepackage{amsmath,upgreek}
\usepackage{titlesec}
\usepackage{longtable,booktabs,threeparttablex}
\titlelabel{\thetitle.\quad}
\definecolor{xlinkcolor}{cmyk}{1,0.6,0,0}
\usepackage[bookmarks=false,         
     pdfnewwindow=true,      
     colorlinks=true,    
     linkcolor=xlinkcolor,     
     citecolor=xlinkcolor,     
     filecolor=xlinkcolor,  
     urlcolor=xlinkcolor,      
final=true
]{hyperref}

\def\papertype{\ \hfill\ Invited Review}

\def\udc{52}
\def\dj{\leavevmode\setbox0=\hbox{d}\kern0pt
\rlap{\kern.215em\raise.46\ht0\hbox{-}}d}

\DeclareUnicodeCharacter{2212}{-}

\begin{document}
\parindent=.5cm
\baselineskip=3.8truemm
\columnsep=.5truecm
\newenvironment{lefteqnarray}{\arraycolsep=0pt\begin{eqnarray}}
{\end{eqnarray}\protect\aftergroup\ignorespaces}
\newenvironment{lefteqnarray*}{\arraycolsep=0pt\begin{eqnarray*}}
{\end{eqnarray*}\protect\aftergroup\ignorespaces}
\newenvironment{leftsubeqnarray}{\arraycolsep=0pt\begin{subeqnarray}}
{\end{subeqnarray}\protect\aftergroup\ignorespaces}
%


\markboth{\eightrm ON THE DISTANCES TO THE GALACTIC SHELL-LIKE SUPERNOVA REMNANTS} 
{\eightrm Uro{\sh}evi{\cj} {\lowercase{\eightit{et al. 2026}}}}

\begin{strip}

{\ }

\vskip-1cm

\publ

\type

{\ }


\title{ON THE DISTANCES TO THE GALACTIC SHELL-LIKE SUPERNOVA REMNANTS}


\authors{D. Uro{\sh}evi{\cj}$^{1}$, B. Vukoti{\cj}$^2$ and M.  An{dj}eli{\cj}$^{1}$}

\vskip3mm


\address{$^1$Department of Astronomy, Faculty of Mathematics,
University of Belgrade\break Studentski trg 16, 11000 Belgrade,
Serbia}


\Email{dejanu@math.rs, milica.andjelic@matf.bg.ac.rs}

\address{$^2$Astronomical Observatory, Volgina 7, 11060 Belgrade 38, Serbia}

\Email{bvukotic@aob.rs}


\dates{}{}


\summary{Determining distances to Galactic supernova remnants (SNRs) is a highly demanding task, principally because radio astronomy techniques remain the main observational tool for exploring these objects. When an SNR is detected solely in the radio regime, the available distance determination methods carry high uncertainties. Consequently, this paper reviews distance determination methods for Galactic SNRs, expanding beyond radio-based techniques to incorporate multi-wavelength approaches. Additionally, we discuss the spatial distribution of shell-like SNRs throughout the entire Galaxy and provide a detailed analysis of how various selection effects influence the completeness of the Galactic SNR sample. We show that the median radio surface brightness increases with increasing SNR heliocentric distance for the Galactic SNR sample. This is likely driven by the volume selection effect known as the Malmquist bias (MB) — referred here as limitation in  both the flux density and the surface brightness — coupled with a bias related to confusion with the Galactic disk background and foreground radio emission as distance to the SNRs increases. We demonstrate that the MB and this distance-dependent confusion bias (DDCB) significantly impact the completeness of the current Galactic SNR catalog. We conclude that these selection effects, which begin to manifest in samples drawn from distances greater than 2 kpc, are mitigated for SNRs located within 4 kpc; this specific sample (\(d < 4\text{ kpc}\)) yields the shallowest slope of the \(\Sigma - D\) relation. Conversely, for samples including remnants beyond 4 kpc, these biases continuously steepen the slope. Consequently, the sample used to calibrate the $\Sigma - D$ relation should consist of SNRs with $d <$ 4 kpc.}



\end{strip}

\tenrm


\section{INTRODUCTION}

\indent

The determination of distances to astronomical objects is a fundamental task in astrophysics across all spatial scales. Without a reliable distance estimate to an object—whether galactic or extragalactic—it is impossible to accurately describe the physical processes associated with it. This review focuses on Galactic supernova remnants (SNRs), specifically analyzing the methods and reliability of their distance determinations, as well as their spatial distribution throughout the Galaxy. 

SNRs are emission nebulae representing the relics of supernova (SN) explosions. They exert a crucial influence on the creation and distribution of metals into the interstellar medium (ISM), the generation of cosmic rays (CRs), and the triggering of newborn stars. However, the energetics of these physical processes cannot be robustly quantified without reliable distance estimates. 

Distance determination for Galactic SNRs presents unique challenges because these objects are primarily detected through radio observations. Due to the poor resolution of single-dish radio observations and the relatively large heliocentric distances of Galactic shell-like SNRs—the closest being located at approximately 600 pc (e.g., \cite{U25}, hereafter U25)—it is impossible to estimate distances via the proper motion of expanding radio shells. While some distance determination methods rely directly on radio continuum observations, they are statistical and highly uncertain. The prominent example is the radio surface brightness-to-diameter ($\Sigma-D$) relation, which carries a fractional distance error of approximately 60\% (U25, and references therein); this method is discussed in detail in the following section. 

Consequently, higher-resolution observations across other wavelengths (optical, UV, X-ray, and $\gamma$-ray) are required, targeting either the SNRs themselves or associated structures such as stars, atomic clouds, and molecular clouds. Nevertheless, a large fraction of Galactic SNRs have only been detected in the radio continuum. For these objects, distances can currently only be determined with high uncertainty using the statistical $\Sigma-D$ method, if \(\text{H}\,\text{\small I}\) observations are not obtained.

The Galactic SNR sample is heavily influenced by severe selection effects. These stem from the limited sensitivity of radio-continuum observations, poor angular resolution, confusion with foreground and background emission nebulae (such as background extragalactic objects), and Malmquist bias (MB). As a distance-dependent selection effect, MB is intrinsically linked to the flux density limits, { or the surface brightness limits (for the non-point, extended, objects)} of radio continuum surveys. As the sampling volume increases, only intrinsically brighter objects can be detected.   Consequently, a relative disproportion between high-brightness and low-brightness objects is expected in any Galactic SNR sample. The sample becomes inherently biased toward high-brightness objects, leading to the omission of most low-brightness remnants. 
{ There are more than 300 detected SNRs in our Galaxy, detected by many different surveys with different sensitivities and resolutions. Due to this, we expect a highly variable MB influence on the Galactic SNR sample.}

{ Additionally, we suggest one more selection effect which depends on distance, essentially related to confusion. Galactic SNRs are objects associated with the thin Galactic disk, and with increasing heliocentric distance, these objects become angularly closer to the Galactic plane and confused with the background (and foreground) radio emission of the Galactic disk. This has a higher impact in directions toward the inner Galaxy (compared to the Sun's Galactic orbit; the first and fourth Galactic longitude quadrants). This distance-dependent confusion bias (DDCB) will "hide" more SNRs by the Galactic disk radio emission as their distance increases, given that lower surface brightness objects are more easily confused by the Galactic disk emission than higher surface brightness objects. As a result, we can see a relative enhancement in the ratio of brighter to dimmer objects with increasing distance. This should be an effect similar to that of the MB. 

In this review, we specifically analyze the coupled impact of MB and DDCB  on the Galactic SNR sample.

Following the overview of the selection effects mentioned in this section, we review the different analyses of the distribution of SNRs throughout the Galaxy, with a particular emphasis on the papers by \citet[hereafter CB98]{CB98} and \citet[hereafter RL22]{RL22}.}

Finally, a brief summary of our main conclusions is presented at the end of this review.

\section{METHODS FOR DETERMINATION OF DISTANCES TO GALACTIC SNRs}
\label{section_calibrators}
\indent
Determining distances to Galactic SNRs is challenging because these objects are generally extended, often lack an identifiable central source, and may be located in regions of complex interstellar structure. In many cases, distance estimates rely on indirect methods involving the kinematics of the surrounding interstellar gas, associations with objects of known distance, or assumptions about the remnant's physical evolution.

Radio observations have traditionally played a central role in SNR distance determination. In particular, \(\text{H}\,\text{\small I}\) absorption measurements against the radio continuum of a remnant can constrain its location relative to intervening neutral hydrogen clouds. When combined with Galactic rotation models and molecular-line observations, these measurements can provide useful kinematic distance limits. Nevertheless, the interpretation of the observed velocities is complicated by the near–far distance ambiguity, deviations from circular Galactic rotation, and uncertainties in the physical association between an SNR and nearby interstellar structures.

Other approaches provide complementary constraints. Optical observations can reveal shock velocities, proper motions, and high-velocity absorption features in the spectra of background or foreground stars. X-ray observations can be used to investigate the thermodynamic state and evolutionary stage of a remnant, while associations with pulsars, masers, molecular clouds, or surviving companion stars may provide independent distance estimates. Statistical methods, including the empirical radio surface-brightness–diameter, $\Sigma - D$ relation, have also been used extensively, although their reliability is affected by intrinsic scatter, calibration uncertainties, and observational selection effects.

The growing availability of multi-wavelength observations and improved stellar distance measurements provides an opportunity to reassess the methods used to determine SNR distances. Rather than relying on a single technique, a combination of independent observational constraints is necessary to identify systematic uncertainties and improve the reliability of individual estimates.

In this section we  summarize the most commonly  used methods to determine distances to Galactic SNRs.
\subsection{Proper motion}
The expansion of an SNR can be investigated by comparing high-resolution optical (or X-ray) images obtained at different epochs. The proper motion of individual shock filaments or other identifiable structures can be measured, providing an estimate of their angular expansion rate. When combined with an independently measured expansion velocity, the proper motion can be used to estimate the distance to the remnant.

For a shock feature moving with an expansion velocity ($v_{\mathrm {exp}}$) and an angular proper motion expansion rate ($\mu$), the distance is given by:

\begin{equation}
d = \frac{v_{\mathrm {exp}}}{\mu}.
\end{equation}

\noindent The expansion velocity is generally determined from optical spectroscopy of emission lines produced by the shocked gas, while the proper motion is obtained from multi-epoch imaging. Usual assumptions taken in this approach are that we are viewing a shock edge-on (reflecting that derived distance is an upper limit) and that the observed filament traces the shock front at each epoch. This approach has been applied to optical filaments in several Galactic SNRs (Kepler SNR - G4.5+6.8, 5.1 kpc \citep{2016ApJ...817...36S}; G65.3 + 5.7, 0.77 kpc  \citep{2004A&A...424..583B}; Cassiopeia A - G111.7-2.1, 3.33 kpc \citep{2014MNRAS.441.2996A}; Tycho - G120.1+1.4, 4 kpc  \citep{2010ApJ...725..894H}; G156.2+5.7, 1.7 kpc \citep{2016ApJ...826..108K}; G327.6 + 14.6 (SN 1006), 2.18 kpc  \citep{2003ApJ...585..324W}). SNRs which are good candidates for application of this method are those with well-defined shock structures,  and with detectable proper motions in reasonable time - so either with high shock velocities (such as remnants of historical SNe), or nearby.

A major limitation is that the measured proper motion and velocity should correspond to the same physical component of the shock. Spectroscopically derived velocity traces post-shock gas rather than the shock front. In addition, the observed expansion may be affected by variations in the ambient density, projection effects and the interaction of the shock wave with surrounding clouds (see, e.g., the effect of shock obliqueness on proper motion velocity in \citet{2015ApJ...803...98S}). Although distance estimates based on angular expansion measurements require careful consideration of the geometry of the remnant, they represent the most direct approach to deriving SNR distance, unfortunately possible  only for a handful of objects.

\subsection{HI absorption}
H I absorption is one of the most widely used techniques for determining kinematic distances to Galactic SNRs. From sample of 215 SNRs with somehow derived distances, presented in RL22,  more than a half of SNRs have distances derived by this method. When an SNR has detectable radio continuum emission, an \(\text{H}\,\text{\small I}\) absorption spectrum can be obtained by comparing the  continuum-inclusive spectrum toward the remnant, with the \(\text{H}\,\text{\small I}\) 21-cm emission spectrum in adjacent regions. Absorption features appear in the observed brightness temperature at velocities corresponding to foreground \(\text{H}\,\text{\small I}\) gas. The key property is that \(\text{H}\,\text{\small I}\) absorption can only be produced by the gas located in front of the continuum source, in this case - an SNR. Thus, the velocity range over which absorption is detected provides information about the position of an SNR. With an assumed, usually circular, model of the rotation of the Galactic disk $V(R)$, radial velocity of an object is, 
\begin{equation}
    V_{\mathrm{r}}=
R_0\left(
\frac{V(R)}{R}-\frac{V_0}{R_0}
\right)\sin l\cos b.
\end{equation}

\noindent From measured radial velocity $V_{\mathrm r}$ and assumed Galactic rotation $V(R)$, galactocentric distance $R$ to this object can be found. Further on, the distance from the Sun can be found from the geometric relation: 
\begin{equation}
R^2=R_0^2+d^2\cos^2 b
-2R_0d\cos b\cos l.
\end{equation}

\noindent The approximation that is usually used is $b\approx0$. The previous equation yields two  possible distances for locations inside the Solar circle, which is called
the kinematic distance ambiguity (KDA). Each radial velocity corresponds to two distances equally spaced on either side of the tangent point, which occurs at the distance of $d_{\mathrm{tan}}=R_0\cos l$. Tangent point is the position where Galactic rotation vector of an observed object is oriented in the line of sight, and hence this is location where the maximum radial velocity (originating from Galactic rotation) in this direction can be measured    -   so called "terminal velocity". For SNRs located toward the inner Galaxy, \(\text{H}\,\text{\small I}\) absorption extending to the terminal velocity provides evidence that the remnant is located at least as far as the tangent point. 

\citet{IL72} first used this method to derive the kinematic distance for 20 SNRs. The method has been developed in greater detail and  improved in combination with the CO lines (see e.g. \citealp{2008A&A...480L..25L,2010ASPC..438..365L}). \citet{2004ApJ...607..855K} presented method which would use \(\text{H}\,\text{\small I}\) absorption of  linearly polarized radio continuum emission (see also \citealp{2022ApJ...941...17B}), to overcome problems with emission from background warm \(\text{H}\,\text{\small I}\) gas. 

Due to observational constraints, complex background and foreground emission subtraction, constructing reliable \(\text{H}\,\text{\small I}\) absorption spectra is still challenging. Additional uncertainty in usage of kinematic method are arising from random motions in the ISM, and generally approximate character of  Galactic rotation curve, neglecting  motions in e.g.  Galactic spiral arms.  To conclude, the distances derived using kinematical methods have intrinsic (inherent to the method) uncertainties greater than $\sim$ 25\% - 30\% \citep{2015A&ARv..23....3D}.

\subsection{Optical extinction methods}
The basic principle of this approach is to compare the extinction toward an SNR with the measured extinction of objects (stars) with known distances in the same direction. The method does not measure the distance to the SNR directly. Rather, it identifies the distance at which the accumulated dust extinction becomes consistent with the extinction observed toward the remnant. Consequently, its reliability depends on the structure of the dust distribution, the quality of the stellar distance estimates, and the physical association between the remnant and the dust features along the line of sight.
Optical extinction $\mathrm{A}_\mathrm{v}$ toward an SNR is derived either from the reddening via the intensity ratios between the two emission lines (mostly Balmer decrement $\mathrm{H\alpha}/\mathrm{H\beta})$, or Hydrogen column density $\mathrm{N}_\mathrm{H}$, usually estimated from the best fitting of X-ray spectrum. 

One of the first ways to use extinction relations to infer distance to an SNR used Red Clump stars (RCs). Red clump (RC) stars are characterized by concentrating in an obvious region of the colour-magnitude diagrams (CMDs) \citep{2009ApJ...707...89G}. They are usually low mass stars in the early stage of core-He burning and used to trace distances, and probe extinction towards Galactic objects, since
the dispersion of their absolute magnitude and the intrinsic colour are small \citep{2016ARA&A..54...95G}. \citet{2018ApJS..238...35S, 2019RAA....19...92S} and \citet{2020A&A...639A..72W}   used data for RC stars from APOGEE, PS1, 2MASS, UKIDSS, WISE and Gaia, to obtain distances for 15, 9 and 34 SNRs, respectively. They report uncertainties in range of 20-30 \%, but with large scatter when compared to other distance estimates (even kinematic ones). This method, in addition to assuming many relations between stellar colors, absolute magnitudes, etc., is limited by the availability of a sufficient number of RCs or stars with both precise distances and extinction measurements, especially for SNRs with a small angular size.

More recently, so called "3D-extintion maps" are used to explore extinction toward SNRs, and inspect jumps in their distribution, and possible relation between these jumps and SNR position \citep{2020ApJ...891..137Z, 2025ApJ...988..176C, 2026AJ....171..307Z, 2026AJ....172..104L}. This approach assumes  that SNR could make significant impact on the surrounding ISM, so  when the light from background stars passes through an SNR, the observed stellar extinction increases sharply at the location of the remnant. By measuring the extinction and distances of a large number of stars, distances of SNRs are estimated by identifying the position of the extinction jump of stars along the SNR sightline. The Gaia DR3 data provides needed stellar distances and interstellar extinction. 
This method currently performs less effectively in
the inner Galaxy, due to high extinction, complex ISM structures, and the limited depth of Gaia observations \citep{2025ApJ...988..176C}. The problem with this approach is that most extinction profiles exhibit several jumps, so connection to the SNR position is not straight-forward.  Very recent works \citep{2026AJ....171..307Z, 2026AJ....172..104L} combine CO line observations with three-dimensional extinction maps to determine distances to SNRs. They use CO emission features related to SNR to identify extinction jump in extinction-distance profiles along the sightlines, which should spatially coincide with SNR. This approach is promising but with several limitations -  identification of physical SNR–MC associations  largely relies on prior multiwavelength evidence, and secondly, depth of current 3D extinction maps are limited by the background star density, especially in most opaque regions of the  Galactic plane.

\subsection{$\Sigma - D$ relation}

A pioneering dynamical modeling of an expanding spherical shell by \citet{1960AZh....37..256S}, relates a directly measurable, distance independent SNR property, a radio surface brightness ($\Sigma_\nu$) to a diameter ($D$) of the SNR:
\begin{equation}
\Sigma_\nu=AD^\beta,  
\label{eq:sigmad}
\end{equation}
with $A$ and $\beta$ representing calibration constants that are mostly dependent on the properties of the environment in which the SNR expand, mainly the density distribution of the surrounding matter.

Surface brightness is related to a luminosity type quantity as:
\begin{equation}
    \Sigma_\nu = \frac{L_\nu}{4\pi d^2 \Omega}=\frac{S_\nu}{\Omega},
\end{equation}
where a solid angle:
\begin{equation}
    \Omega =  \frac{\pi}{4}\left(\frac{D}{d}\right)^2.
\end{equation}
With directly measurable angular diameter of an SNR:
\begin{equation}
    \theta = \frac{D}{d},
\end{equation}
$\Sigma_\nu$ can be expressed as:
\begin{equation}
    \Sigma_\nu\left[\frac{\mathrm W}{\mathrm m^2\ \mathrm Hz\ \mathrm sr}\right] = 1.505 \times 10^{-19} \frac{S_\nu[\mathrm Jy]}{{\theta[\mathrm ']}^2}.
\end{equation}

If the distance $d$ to an SNR is determined independently, $\Sigma_\nu$  and $D$ can be calculated from measured $S_\nu$ and $\theta$. With sufficiently numerous and complete sample of SNRs, which have independently determined distances, it is possible to calibrate the $\Sigma_\nu-D$ relation (Eq. \ref{eq:sigmad}) and statistically determine $A$ and $\beta$. $\Sigma_\nu-D$  relation is applicable to shell type
SNRs, but it can also be used for composite remnants, if it is possible to separate the surrounding shell flux and flux originating from the central regions.

Different statistical methods have been used to calibrate this relation: minimizing vertical off-sets, orthogonal fitting, and, lastly, the use of random resampling to obtain the probability density function (PDF) for the data distribution (CB98, \citet{2005MNRAS.360...76A, 2014SerAJ.189...25P}, U25). The PDF method gives the distribution of distances for a certain surface brightness, and fractional errors for this method are $\sim$ 60\% (U25). The $\Sigma_\nu-D$ relations have a large spread in  data used for its calibration, which is expected for SNRs expanding in different densities and in different evolutionary stages. Therefore,  usage of distance estimations from $\Sigma_\nu-D$ dependencies  should be taken with caution. Nevertheless, for many  SNRs, which have been detected solely in radio continuum radiation, the $\Sigma_\nu-D$ relation is the only tool to estimate the distance.

\section{SELECTION EFFECTS}

Identifying Galactic SNRs is generally challenging due to their extended structures, combined with interference from the Galaxy’s diffuse synchrotron background and numerous \(\text{H}\,\text{\small II}\) regions emitting at identical radio frequencies. Furthermore, the surface brightness of many SNRs is comparable to or lower than that of the background and nearby confusing sources. Consequently, radio surveys capture only a fraction of the total Galactic SNR population — due to the phenomena known as selection effects, or biases. These observations primarily overlook faint and young compact SNRs owing to different biases. Identifying large, faint remnants remains a difficult task because their surface brightness falls below the detection threshold, compounded by their complex structures. Furthermore, characterizing young compact SNRs is challenging because they lack a resolved shell-like morphology, making them difficult to distinguish from unresolved extragalactic sources.  

Samples composed of Galactic and extragalactic SNRs are under the influence of various selection effects. These effects are related to observational sensitivity, confusion with other emission nebulae, angular resolution, distance (MB+DDCB), the evolutionary status of the SNRs, and the surrounding environmental density, among other factors. In addition, distances to Galactic SNRs are mostly unreliably determined, which creates another obstacle for a proper analysis of the compiled samples. The influences of these biases, on Galactic and extragalactic SNR samples have been analyzed in, e.g.: CB98 \citet[hereafter U05]{U05}, RL22, and in references therein.

Sensitivity and confusion selection effects are closely interdependent. Naturally, the detection of faint SNRs is strictly dependent on survey sensitivity. While increased sensitivity allows for clearer distinction between unrelated, close-proximity objects, many more distant remnants remain undetected due to foreground confusion from overlapping SNRs and star-forming regions. In specific regions of the Galaxy, the intense emission from these foreground objects dominates the line of sight, making the identification of background sources exceptionally difficult. This challenge is further compounded in the Galactic plane, where the bright Galactic synchrotron background severely hinders detection. Consequently, although the predicted Galactic SNR population numbers in the thousands, observational constraints limit actual detections to only a few hundred (RL22).

Sensitivity and confusion biases are significantly more severe in extragalactic SNR samples than in Galactic ones. This discrepancy is expected since radio flux density (or analogous physical quantities at other frequencies) decreases with the square of the distance, thereby emphasizing the confusion bias in extragalactic samples. Similarly, the previously mentioned angular resolution bias is also more pronounced in extragalactic surveys, making it more difficult to distinguish remnants from unresolved, distant background sources with small angular sizes. However, a major advantage of extragalactic samples for subsequent analysis lies in distance determination; because all SNRs within a targeted galaxy are situated at approximately the same distance, these samples are inherently better calibrated than their Galactic counterparts. Finally, sensitivity bias in extragalactic SNR samples flattens the slopes of the \(\Sigma - D\) relations, making them shallower than would be expected in the absence of selection effects, as demonstrated by U05 and \citet{U10}. { In the last decade, a few deeper surveys have provided better sensitivity  \citep[e.g.][]{W19,R20}. Nonetheless, the concept of flattening of the \(\Sigma - D\) relations must be present, although its impact is reduced.}

The selection effects related to the evolutionary status of SNRs and the environmental densities in which they expand are more severe for extragalactic samples than for Galactic ones. Their influence is also present in Galactic samples, but it is attenuated since these biases are inherently frequency-dependent. Due to the heavy absorption of optical and X-ray emissions within the Galactic plane, primary observational techniques for Galactic SNRs rely on radio frequencies rather than optical and X-ray bands. Conversely, optical wavelengths yield the most efficient observations for detecting extragalactic SNRs. However, optical detections of extragalactic SNRs are biased toward evolutionarily older remnants expanding in lower-density environments. This contrasts with radio and X-ray detections, which are biased toward younger remnants and those expanding in denser environments. Optical detections heavily depend on identifying \([\text{S}\,\text{\small II}]\) line radiation, which inherently favors older SNRs, primarily those in the radiative phase of evolution \citep[see][and references therein]{V23, U26}. Furthermore, optically detected SNRs are biased against \(\text{H}\,\text{\small II}\) regions due to observational confusion with \(\text{H}\alpha\) emission. Because \(\text{H}\,\text{\small II}\) regions are typically associated with higher-than-average  ISM densities, optically selected SNR samples are naturally skewed toward lower ISM densities. On the other hand, SNRs detected in the radio and X-ray bands are frequently associated with star-forming regions and are thus biased toward higher ISM densities \citep[see][]{P00}.

The MB and DDCB are the distance-dependent selection effects, meaning their impact on extragalactic samples are negligible.  However, their impact can be severe in Galactic SNR samples. A detailed analysis of these biases effects and their specific influence on the Galactic sample is presented in Section 4 of this review.

\section{DISTRIBUTION OF GALACTIC SNRs}
\indent

\subsection{Historical Models}
\label{subsec:historical}

Reconstructing the spatial, radial, and vertical distribution of Galactic shell  SNRs remains a fundamental challenge in understanding the Milky Way's star-formation history and ISM energetics. Early attempts to map the Galactocentric radial profile ($R$) relied on limited datasets and distinct statistical frameworks, are listed here:

\begin{itemize}
    \item \citet{IL72} utilized a derived luminosity function to correct for flux-limited sampling, concluding that the SNR surface density was essentially uniform out to $R = 8\text{~kpc}$ before undergoing an abrupt truncation beyond $10\text{~kpc}$.
    \item \citet{K74} implemented empirical scaling factor adjustments to offset selection effects, which conversely revealed a radial profile of SNR distribution that peaked much closer to the Galactic Center at $R \approx 5\text{~kpc}$.
    \item \citet{vdB88} focused on the apparent longitudinal ($l$) distribution, noting a high, remarkably uniform concentration of remnants spanning $55^\circ < l < 345^\circ$. They interpreted this asymmetry as evidence that a vast majority of inner-Galaxy remnants are structurally localized within a nuclear ring situated at $R = 6.5\text{~kpc}$.
    \item \citet{LW89} approached the spatial distribution by assuming strict axisymmetry around the Galactic Center and a near-complete observational sample within a local $2\text{~kpc}$ solar neighborhood. Employing an iterative series of boundary corrections, they derived a surface density gradient resembling Kodaira's model and estimated the total population of Galactic SNRs---bounded by a surface brightness threshold of $\Sigma > 3 \times 10^{-22}\text{~W~m}^{-2}\text{~Hz}^{-1}\text{~sr}^{-1}$---to be $(485 \pm 60) / f_1$, where $f_1$ represents the localized completeness factor.
    \item In order to reduce observational selection effects, CB98 adopt a methodology originally established by \citet{N87} for pulsar distributions. This approach centers on evaluating a scale factor defined by the ratio between number of the predicted and the actually observable shell SNRs within a designated volume. Determining these scale factors provides a precise estimation of the intrinsic SNR surface brightness distribution. In line with the assumptions of \citet{L91}, CB98 consider the observational surveys of shell SNRs to be reasonably complete up to a heliocentric distance of 3~kpc, treating this local sample as representative of the wider Galaxy. The derived $\Sigma$-distribution, illustrated in their Fig.~2, can be modeled via a Gaussian profile characterized by a lower threshold cutoff at $\Sigma_{\mathrm c}=5\times 10^{-23}\text{~W~m}^{-2}\text{~Hz}^{-1}\text{~sr}^{-1}$, which maps to a characteristic remnant age of approximately $t \sim 10^6$~yr.

    \item To evaluate the density distributions of Galactic SNRs, RL22 implemented two distinct approaches. Their first methodology (Method 1) utilizes correction factors aimed at reducing selection effects to establish a binned density profile; however, the resulting distribution exhibits a high sensitivity to minor fluctuations. Due to the combined impact of data sparseness and model limitations, Method~1 predicts a total population of merely $\sim 1000$ SNRs, whereas independent tests indicate that the actual abundance might be closer to $\sim 3500$ Galactic remnants. Alternatively, their second framework (Method~2) assesses functional expressions for both the SNR surface density and the corresponding correction factor by fitting these models directly to observed data. While these models demonstrate consistency within the solar neighborhood, they exhibit divergence when approaching the Galactic center. Furthermore, the determination of optimal parameters for more sophisticated models remains constrained by the limited sample size of the currently observed SNR population. Method~2 yields a broader estimation of $\sim 2400$--$5600$ remnants. Both models give that all total Galactic SNR predictions consistently exceeding $1000$. Based on these findings, RL22 concluded that expanding the current sample of observed SNRs is crucial for reducing uncertainties in both the absolute population size and its underlying radial distribution.

\end{itemize}

\subsection{CB98 Framework}
\label{subsec:cb98_limits}

The shift toward eliminating observational selection effects are emphasized  in framework introduced by CB98. While their model successfully described the impact of the distance-dependent biases on Galactic scales, its practical implementation suffers from a small methodological inconsistency.

Remarkably, CB98 explicitly identified the signature of volume selection bias within their own data. As demonstrated in their Fig. 2, they noted that their full calibration sample of 37 remnants was shifted toward higher surface brightnesses and luminosities when contrasted against a sub-sample of 20 relatively local remnants located within $d \le 3\text{~kpc}$. Within this local 3~kpc solar neighborhood, survey incompleteness and distance-dependent biases are minimized, rendering these 20 objects an approximately bias-free baseline. 

Despite empirically verifying that the remaining 17 distant remnants were affected by biases, CB98 nonetheless calibrated their final $\Sigma-D$ relation using the entire contaminated pool of 37 remnants (including Cas A). They demonstrated that introducing a weighted fitting procedure flattened the $\Sigma - D$ slope from $-2.64$ to $-1.68$, directly quantifying the distorting influence of the distance-dependent biases on the relation's parameters. Interesting, they did not publish an alternative calibration relation using the 20 local, approximately biased-free remnants. By incorporating the distant, flux-selected objects, their derived empirical slope absorbed some systematic errors. Because intrinsically luminous remnants were over-represented in the calibrator list, the baseline $\Sigma-D$ scale became artificially skewed, propagating distance errors when subsequently applied to determine parameters for uncalibrated shell remnants across the Galactic disk.

\subsection{Updated Galactic SNR distrubution: RL22}
\label{subsec:rl22_limits}

The most comprehensive modern consolidation of Galactic SNR parameters is presented by RL22.  Their work primarily aims to evaluate the radial distribution of Galactic SNRs and the corresponding impact of observational biases. They compiled and consistently recalculated Galactic SNR distances for 215 remnants using a standardized Galactic rotation curve. They account for selection effects using two distinct approaches: either by empirically defining correction factors as the inverse of the selection function (where the function value is less than unity), or by expressing the selection function in a functional form. As noted previously in this review, these approaches are designated as Method 1 and Method 2, respectively. Through the application of Method 1, they obtained a lower limit of $1050 \pm 145$ for the estimated number of SNRs. The functional forms employed in Method 2 are designed to account for two main contributing factors to selection effects: first, the difficulty in detecting SNRs against the bright Galactic synchrotron background, and second, the varying sensitivity of surveys across different regions of the Galactic plane. Method 1 yielded approximately 3500 SNRs, whereas Method 2 predicted a range between 2400 and 5600. Given that only about 300 Galactic SNRs have been observed to date, the vast majority remain undiscovered. Most of these missing remnants are located within the Galactic plane. Specifically, at least 90\% of the 215 Galactic SNRs with known distances reside at a Galactic height of \(z\lesssim 200\) pc. Furthermore, most SNRs in the Galactic plane originate from core-collapse (CC) events and are associated with star-forming regions. Consequently, RL22 concluded that the observed SNR sample is incomplete due to prominent selection effects.


Although the RL22 catalog provides a substantial observational baseline for this review, their analysis was based on an overly inclusive sample of 215 SNRs with determined distances. This sample is arguably too large to maintain statistical reliability, as many of these distances are affected by high uncertainties. Indeed, these errors often exceed those of the updated \(\Sigma - D\) relation by, for instance, U25. Calibrated using  69 Galactic SNRs with reliably estimated distances, this relation exhibits fractional distance errors up to a maximum of 65\%. For example, RL22 adopted the "far" distance of 10.4 kpc for SNR G346.6$-$0.2, despite the available range spanning from 5.5 kpc (near) to 11 kpc (far). They strictly avoided distances determined via the \(\Sigma-D\) method. 

\color{black}
Additionally, RL22 treat survey incompleteness primarily through distance-dependent, integrated scaling metrics rather than explicitly deconvolving the distance-independent selection effects imposed by MB+DDCB. Consequently, neither the volume-corrected models of CB98 nor the parameters presented in RL22 offer a pristine, MB+DDCB-free map of the Milky Way's remnant population.

\subsection{Revised distribution of Galactic SNRs based on their radio surface brightness}

This review presents a newly calculated radio surface brightness distribution of Galactic SNRs. By an analysis of the influence of MB+DDCB on the Galactic SNR sample, we aim to address the gap between observed and expected SNR distributions that exists for almost three decades.

\begin{figure}
\centering
\includegraphics[width=0.7\columnwidth, keepaspectratio]{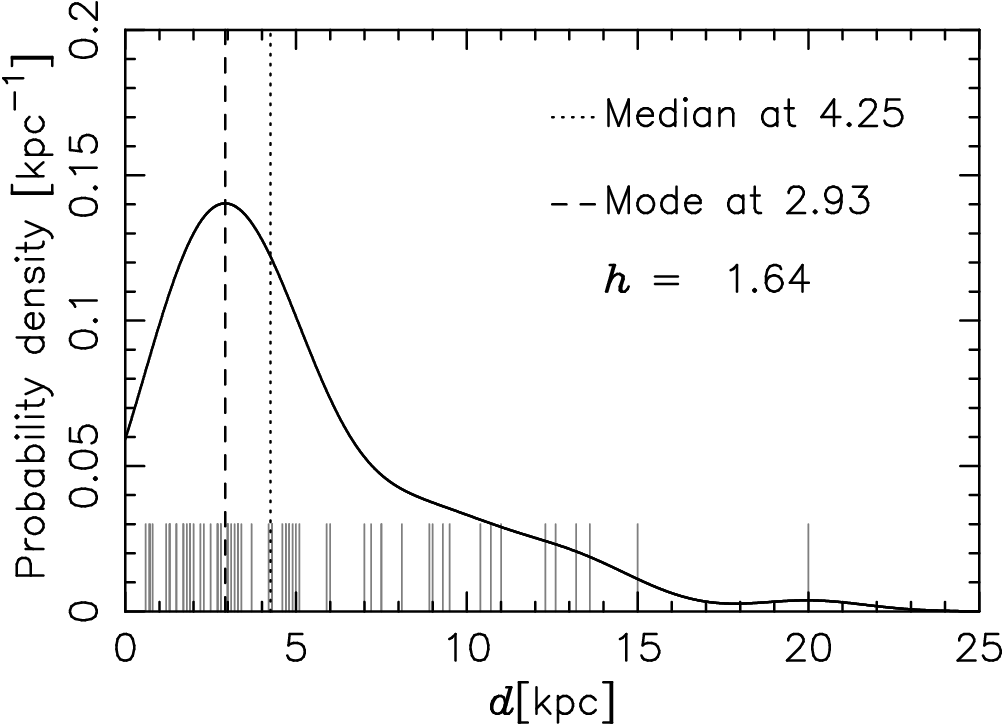}
\includegraphics[width=0.7\columnwidth, keepaspectratio]{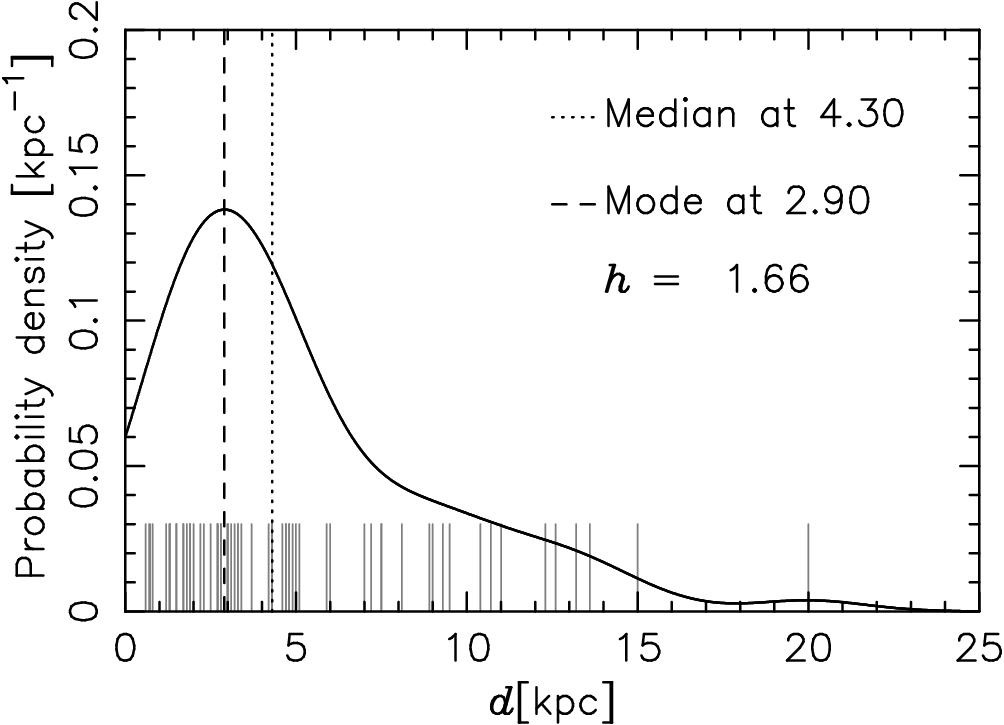}\\

\caption{Probability density distribution over distance for calibration sample from U25. Lower panel presents the sample with CasA excluded. Data is designated with gray vertical dashes on the horizontal axis. The values for a Gaussian kernel smoothing width and distribution mean and median value are designated on the plot. }
\label{fig_pdf_distance}
\end{figure}
\begin{figure}
\centering
\includegraphics[width=0.7\columnwidth, keepaspectratio]{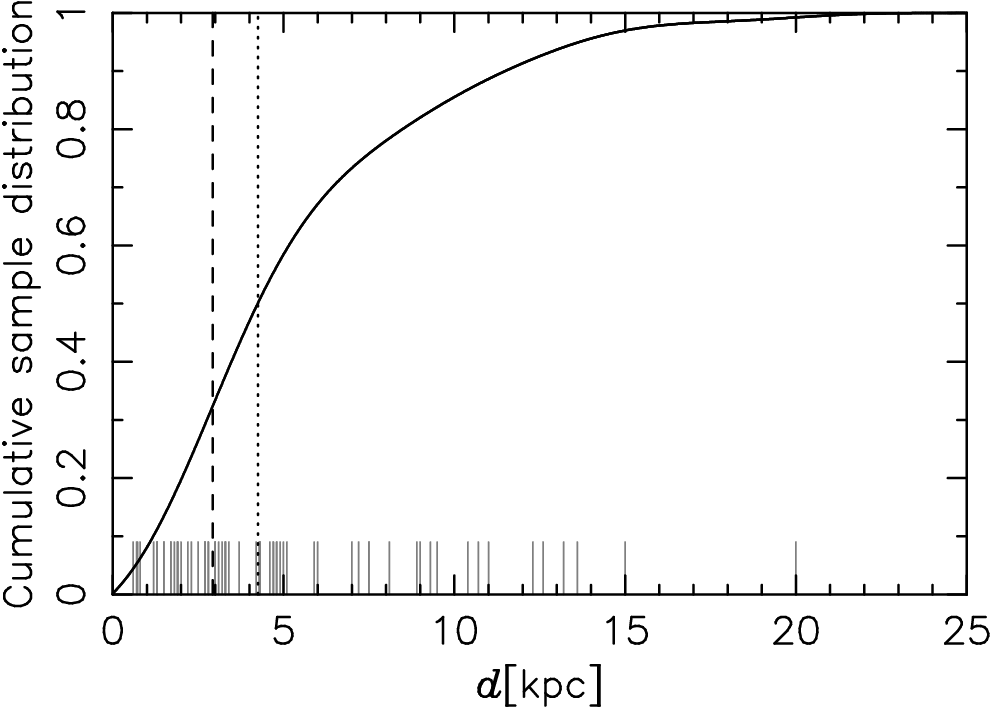}
\includegraphics[width=0.7\columnwidth, keepaspectratio]{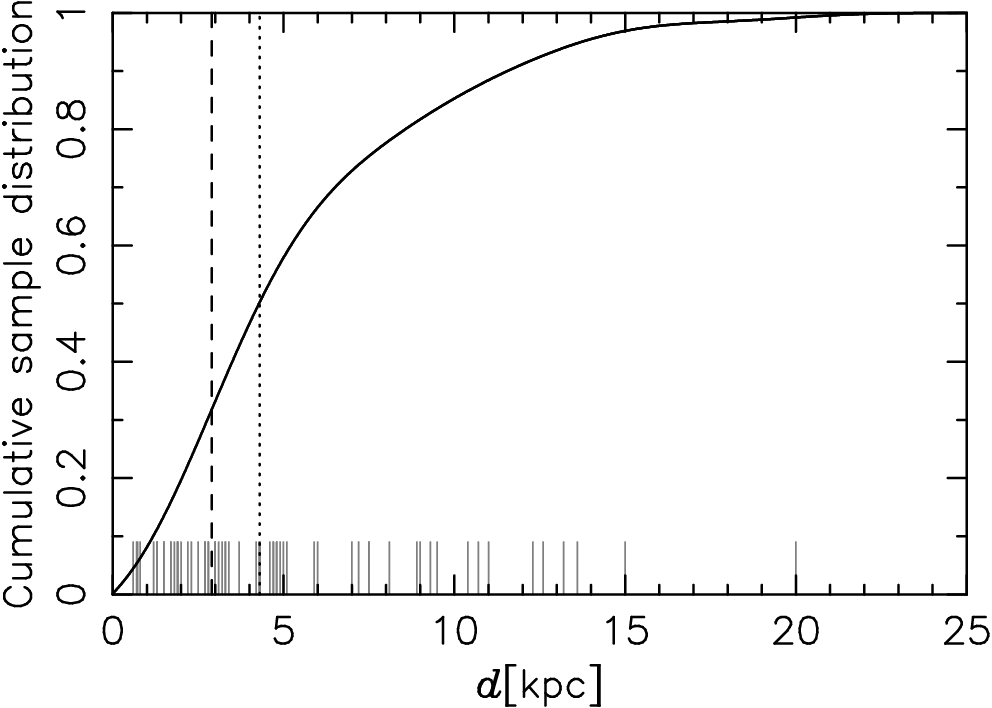}\\
\caption{Cumulative distribution over distance for calibration sample from U25. Lower panel presents the sample with CasA excluded. Data is designated with gray vertical dashes on the horizontal axis. }
\label{fig_cum_distance}
\end{figure}

To generate the SNRs distribution with distance we use a kernel smoothing method, similar as described in U25. A Gaussian kernel width ($h$) is estimated from maximum likelihood cross validation \citep{Duin1976,2013pss2.book..445F}.  The smoothed probability density SNR distance distribution for U25 calibrating sample of Galactic SNRs is calculated and normalized at $0-25\,$kpc interval and is presented in Fig.  \ref{fig_pdf_distance}, while its cumulative distribution is in Fig.  \ref{fig_cum_distance}. Distribution values for median and mode  are shown in Fig.  \ref{fig_pdf_distance}, but are also plotted in Fig.  \ref{fig_cum_distance}. 

As  Cassiopeia A SNR (CasA) is the brightest object in the sample (distance of $3.3\,$kpc), we make surface brightness distributions for both full U25 sample, and without  CasA. For consistency, we also plot both sub-samples for probability distributions (Fig. \ref{fig_pdf_distance}), although the change between these distributions is negligible. The highest frequency of object's occurrence is at $\approx 3\,$kpc while the median value is at  $ 4.25\,$kpc. This indicates a notable asymmetry tail of the distribution, starting at $\approx 7\,$kpc, towards the further SNRs, with higher brightness. 

\begin{figure}
\includegraphics[width=0.99\columnwidth, keepaspectratio]{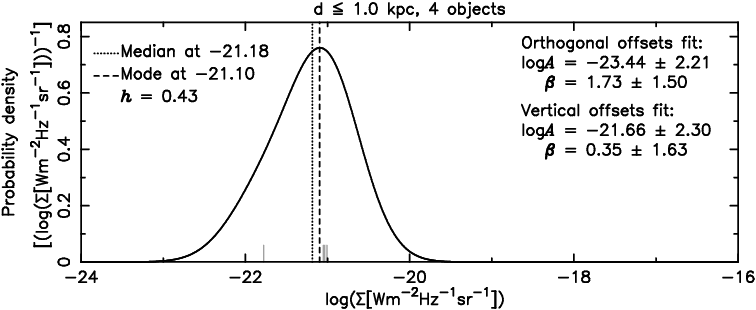}
\includegraphics[width=0.99\columnwidth, keepaspectratio]{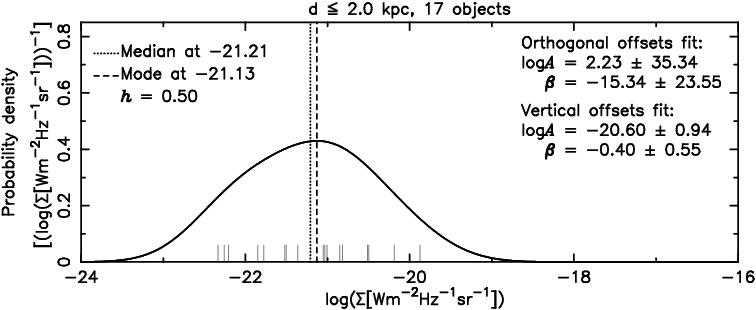}
\includegraphics[width=0.99\columnwidth, keepaspectratio]{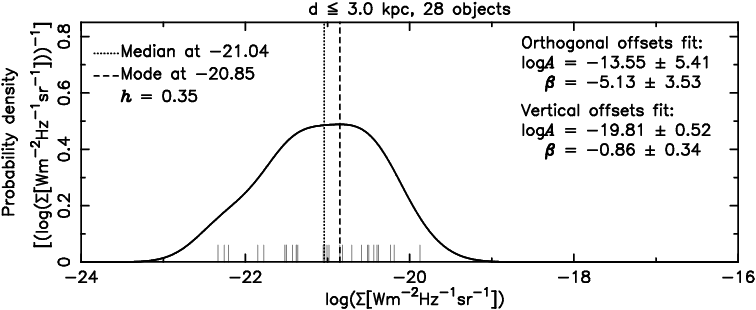}\\

\caption{Smoothed probability density distributions in $\log \Sigma$ of U25 Galactic SNR sample. U25 sample is divided in 1~kpc step sub-samples, as designated on the panels. The surface brightness of objects that are included in each panel are shown with gray dashes. The distributions were smoothed with Gaussian kernel, whose width ($h$) is given for each sub-sample. For the presented $\log \Sigma-\log D$ fit parameter uncertainties are calculated as a 70\% quantile, symmetric around the median.}
\label{fig_pdf_sigma_do3}
\end{figure}

\begin{figure*}
\includegraphics[width=0.99\columnwidth, keepaspectratio]{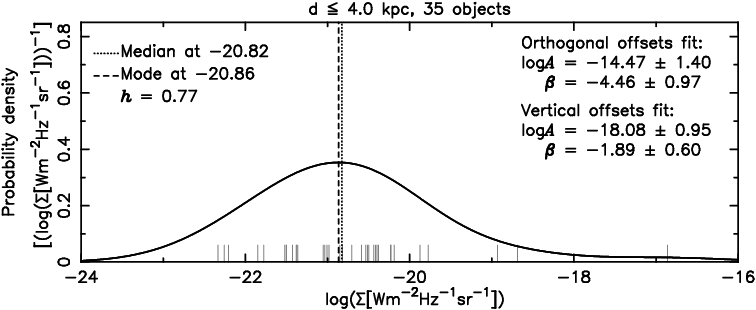}
\includegraphics[width=0.99\columnwidth, keepaspectratio]{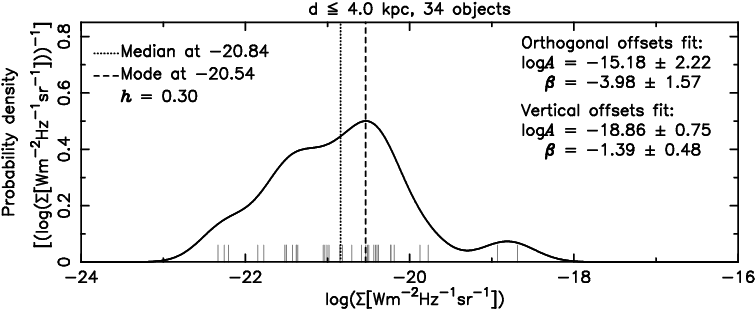}\\
\includegraphics[width=0.99\columnwidth, keepaspectratio]{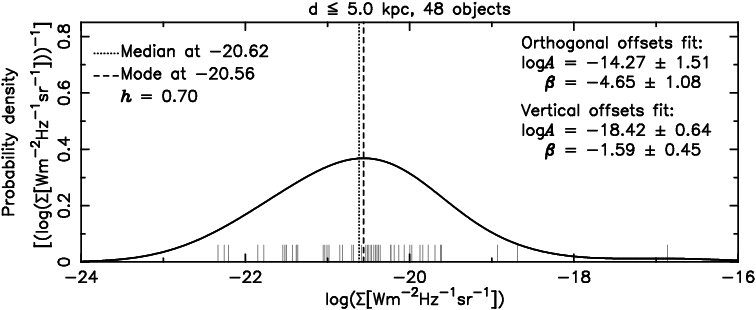}
\includegraphics[width=0.99\columnwidth, keepaspectratio]{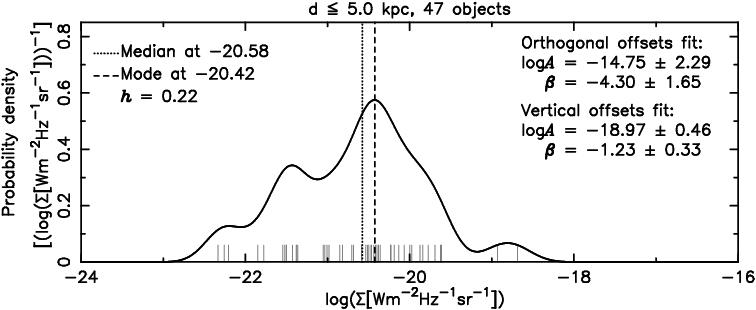}\\
\includegraphics[width=0.99\columnwidth, keepaspectratio]{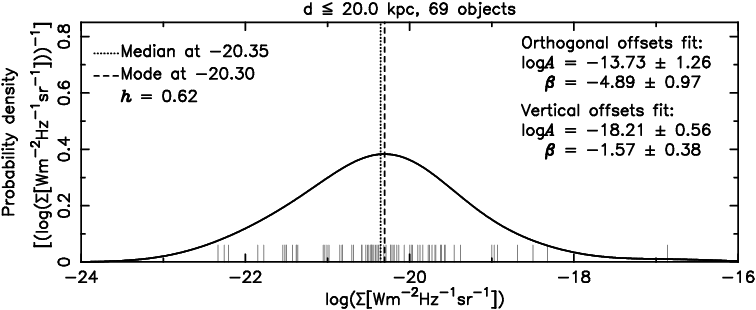}
\includegraphics[width=0.99\columnwidth, keepaspectratio]{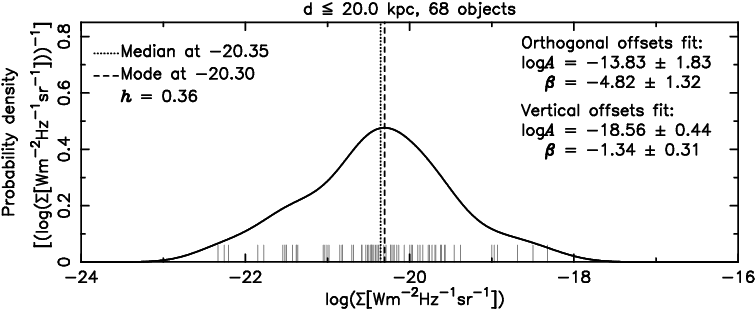}\\

\caption{Same as Fig.  \ref{fig_pdf_sigma_do3}, with right hand side column panels presenting samples without CasA.}
\label{fig_pdf_sigma_preko3}
\end{figure*}

Unlike the distance distribution, the distribution in $\log\Sigma$ is significantly more influenced when CasA is excluded from the sample (Figs. \ref{fig_pdf_sigma_do3} and \ref{fig_pdf_sigma_preko3}). The Figs. \ref{fig_pdf_sigma_do3} and \ref{fig_pdf_sigma_preko3} present distance constrained samples from U25 calibrating $\Sigma-D$ sample. In addition to distributions parameters the $\log\Sigma-\log D$ fit parameters are also presented on those plots for the purpose of comparing the MB influence on calibration parameters, notably the $\log\Sigma-\log D$ slope. The fitting is performed for both, vertical and orthogonal offsets from the best fit line. The uncertainties of the fit parameters were calculated using the bootstrap method \citep{efron1993introduction} pseudo-random resampling with replacement and given as a 70\% quantile range, symmetric around the median values of the fit parameters for $1000$ bootstrap resamples. The pseudo-random numbers were generated with SIMD oriented fast Mersenne Twister 
random number generator \citep{SaitoMatsumoto2008}.

It is evident that the removal of CasA from the sample significantly changes the shape of the distribution, shortening the smoothing length $h$ which makes the resulting samples multi-modal but with one dominant peak. While the median value shows a very little change the mode is slightly more shifted towards the  lower brightness for the samples without CasA. It is notable that as the distance constraint increase, $\log \Sigma$ values for mean and mode are also increasing from $\approx -21.2$ to $\approx-20.3$, (see Fig.~\ref{fig_pdf_sigma_preko3}) indicating that the sample might be biased towards the detection of brighter objects. The distributions of sub-samples including CasA appear fairly symmetric with a similar appearance of both tails. In contrast, with the CasA removed, the distributions appear slightly more pronounced in the lower brightness part. This is an expected effect, as CasA is 100 times brighter than the second in brightness SNR in the sample.

\begin{figure}
\centering
\includegraphics[width=0.65\columnwidth, keepaspectratio]{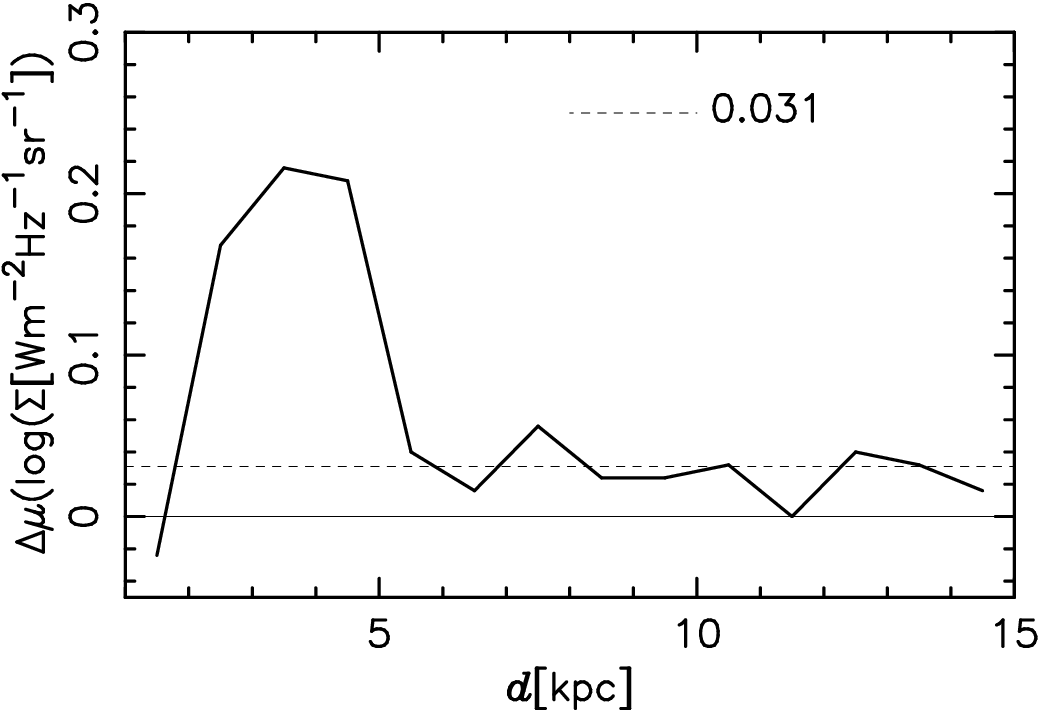}
\includegraphics[width=0.65\columnwidth, keepaspectratio]{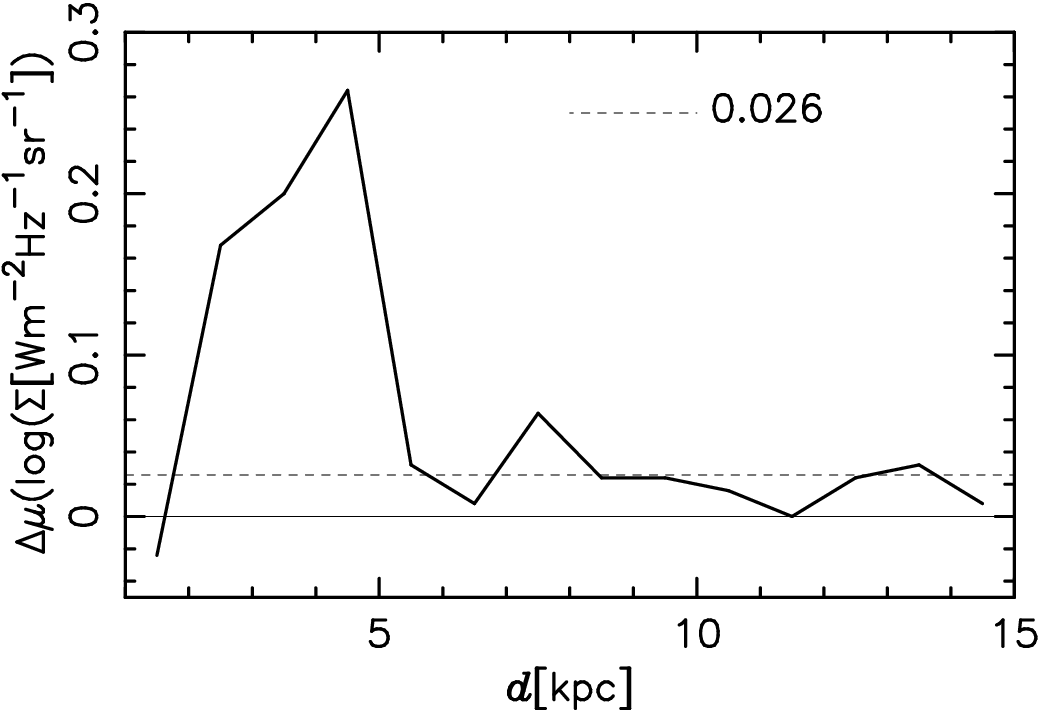}\\
\caption{ First order differences of the median value of surface brightness for distance constrained sub-samples from U25 calibration sample. Median values are calculated same as in Figs. \ref{fig_pdf_sigma_do3} and \ref{fig_pdf_sigma_preko3}, with resolution of $1$ kpc. Dashed line presents mean value, as designated on the plot, for differences at distances larger than $5$ kpc excluding zero values. Lower panel is for the samples without CasA. }
\label{fig_pdf_sigma_median_dif}
\end{figure}

Fig.  \ref{fig_pdf_sigma_median_dif} shows first order differences of the median value of surface brightness for distance constrained sub-samples calculated at $1\,$kpc steps for in the $1-25\,$kpc interval. Highly dominant peak of the plotted line, representing the highest changes in median values, appears in the $2-5\,$kpc interval and is broader at the top with CasA presents in the sample. A highest part of that peak, presents the inflection point of median change in $2-5\,$kpc interval and is located at $\approx4\,$kpc.

\begin{figure*}
\includegraphics[width=0.65\columnwidth, keepaspectratio]{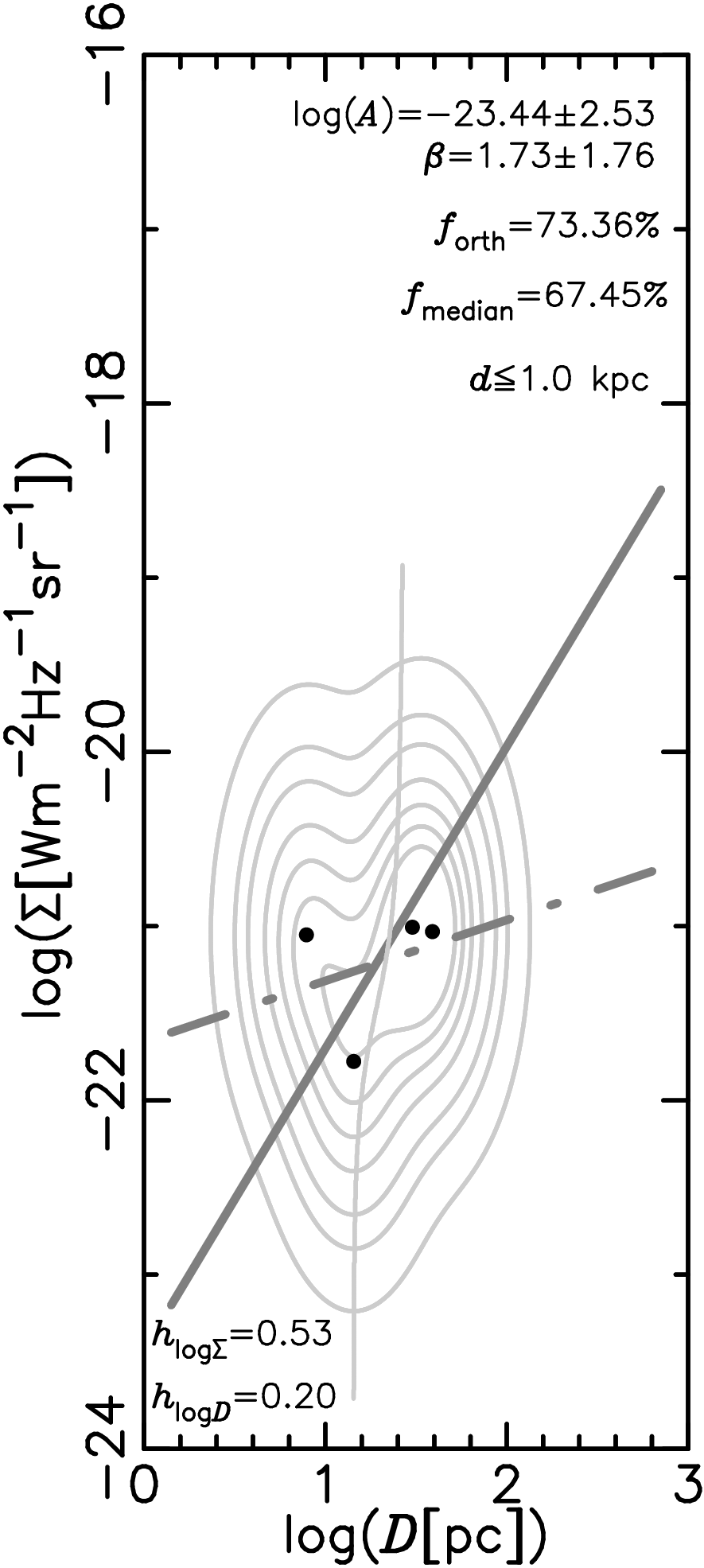}
\includegraphics[width=0.65\columnwidth, keepaspectratio]{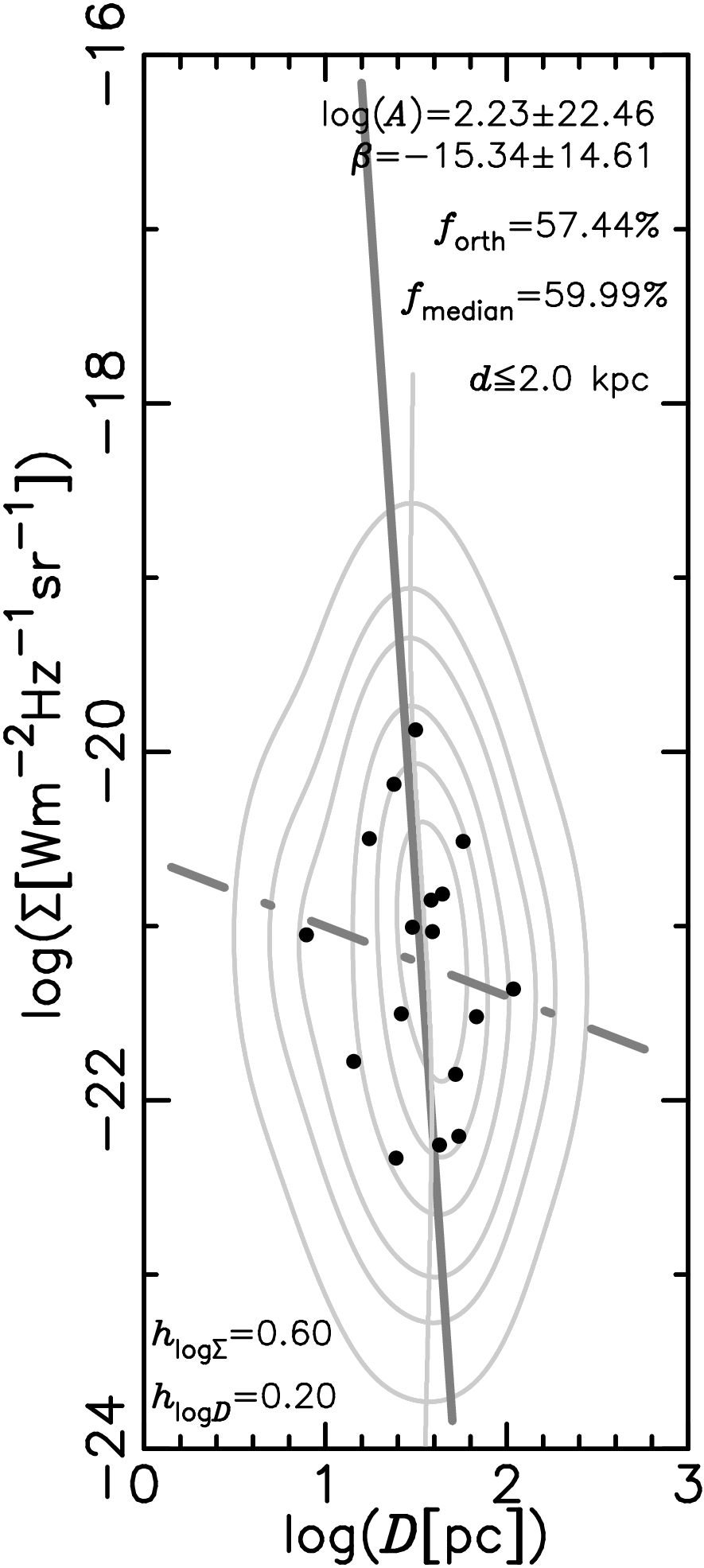}
\includegraphics[width=0.65\columnwidth, keepaspectratio]{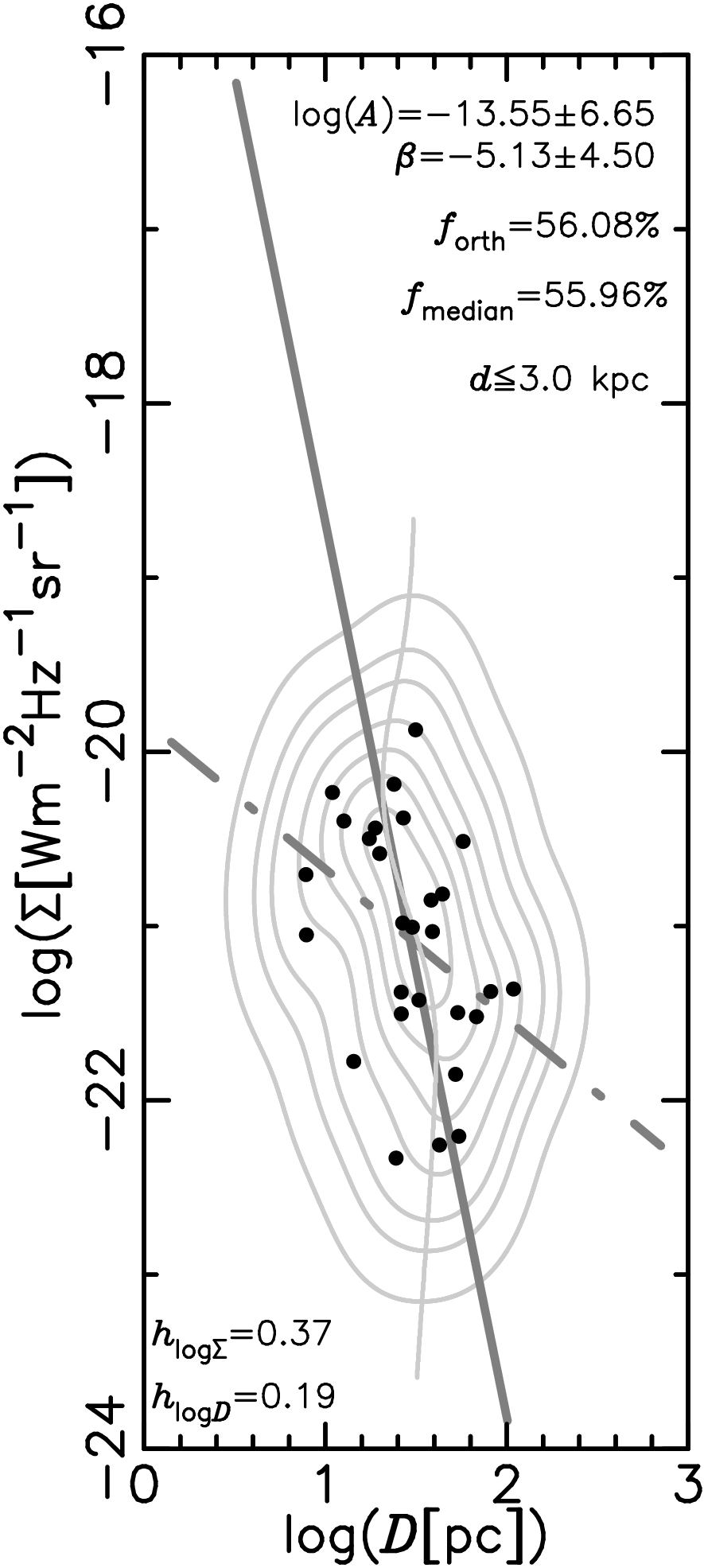}\\

\caption{Calibration SNR sample from U25 with different distance constraints designated on each panel. Dark gray lines are $\log\Sigma-\log D$ fits: solid line -- orthogonal offsets, dash-dot line -- vertical offsets. Light gray line designates median values of diameter distributions for the corresponding surface brightness values for the data normalized probability density matrix (contours, also light gray). Contour levels are at 0.01, 0.05, 0.1, 0.2, 0.3, 0.4 and 0.5. The orthogonal fit parameters, optimal kernel widths $h$ for data probability density calculation and fractional distance errors $f$  for both, orthogonal fit and median values of diameter distributions at corresponding surface brightness values are designated on the plot. Data is designated with black points. }
\label{fig_pdf_sigma_D_do3}
\end{figure*}

\begin{figure*}
\centering
\includegraphics[width=0.6\columnwidth, keepaspectratio]{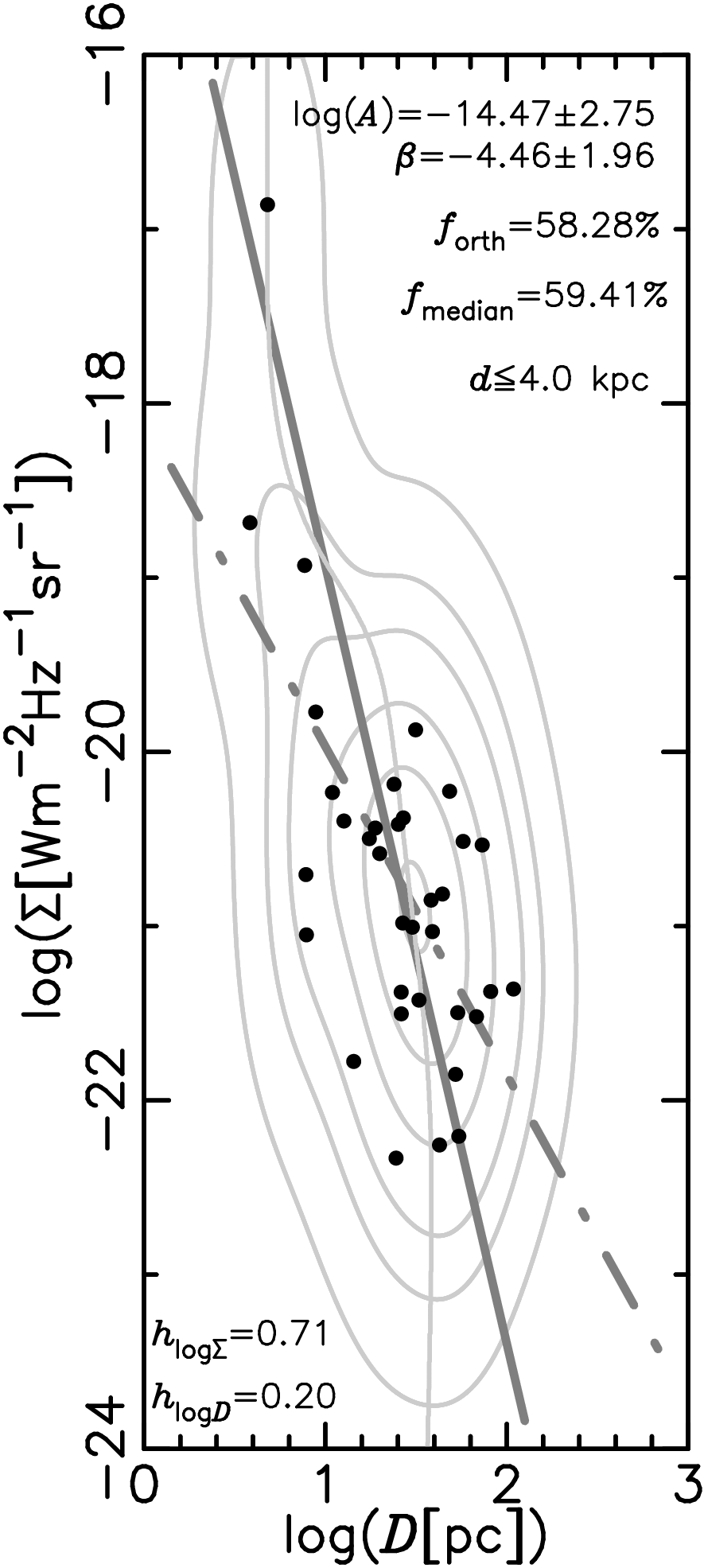}
\includegraphics[width=0.6\columnwidth, keepaspectratio]{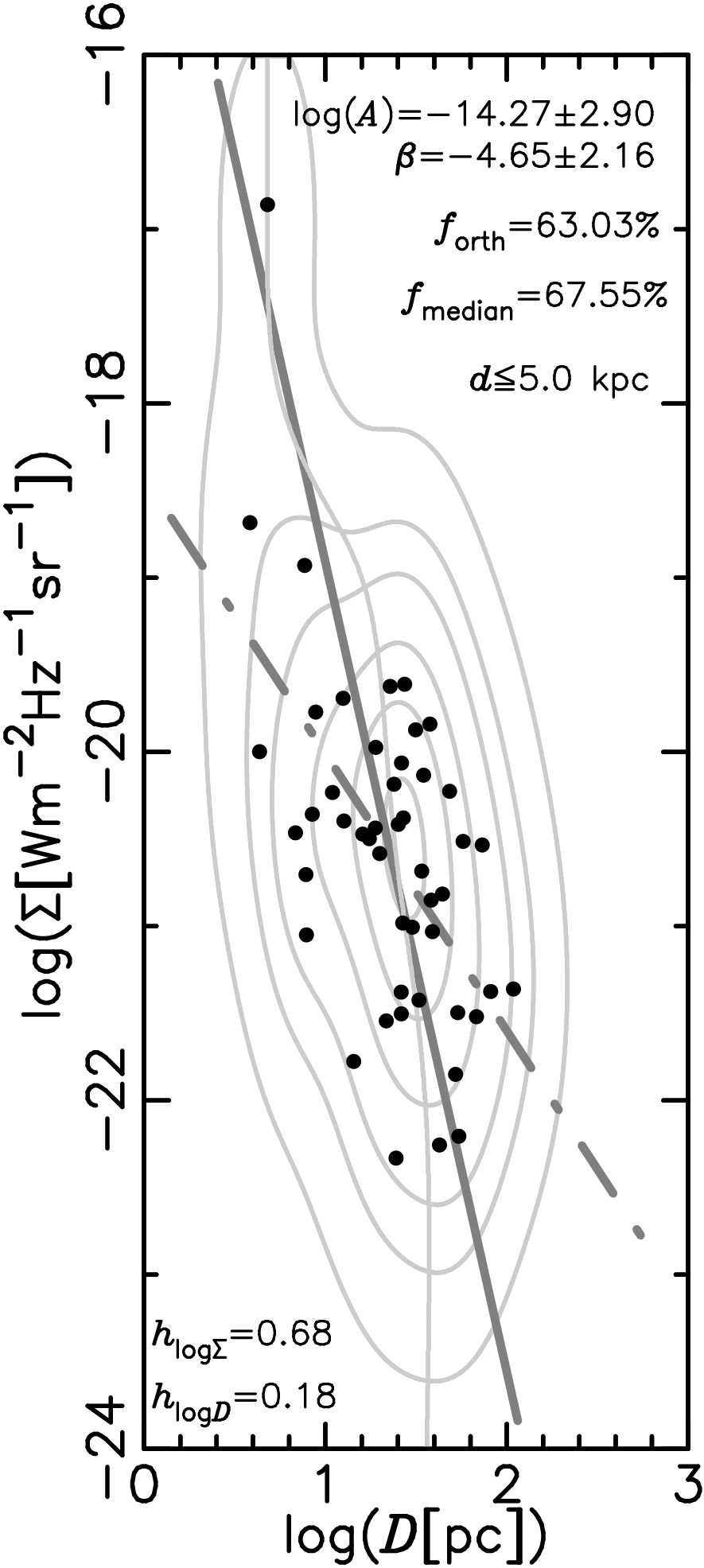}
\includegraphics[width=0.6\columnwidth, keepaspectratio]{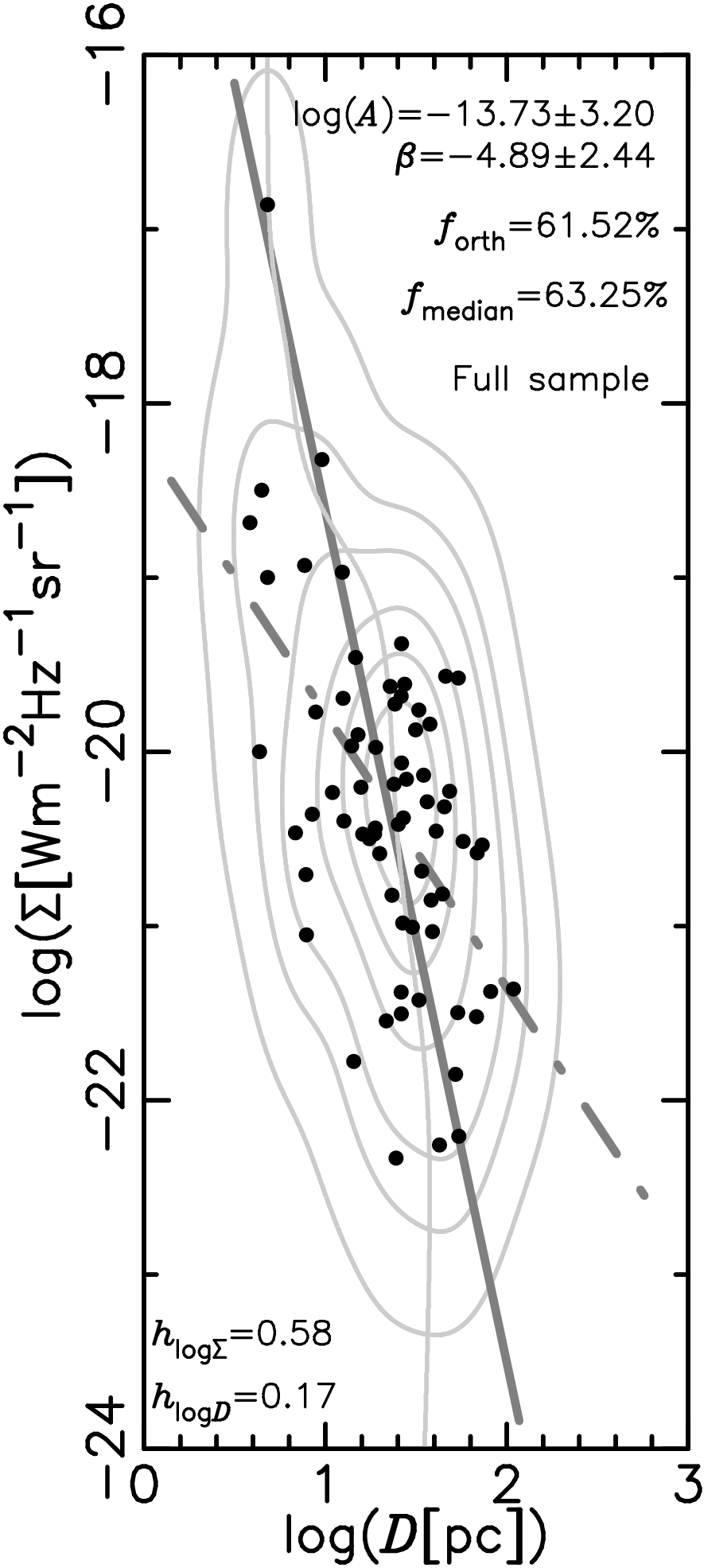}\\
{\setlength{\fboxsep}{0pt}
\setlength{\fboxrule}{2pt}
\fbox{\includegraphics[width=0.6\columnwidth, keepaspectratio]{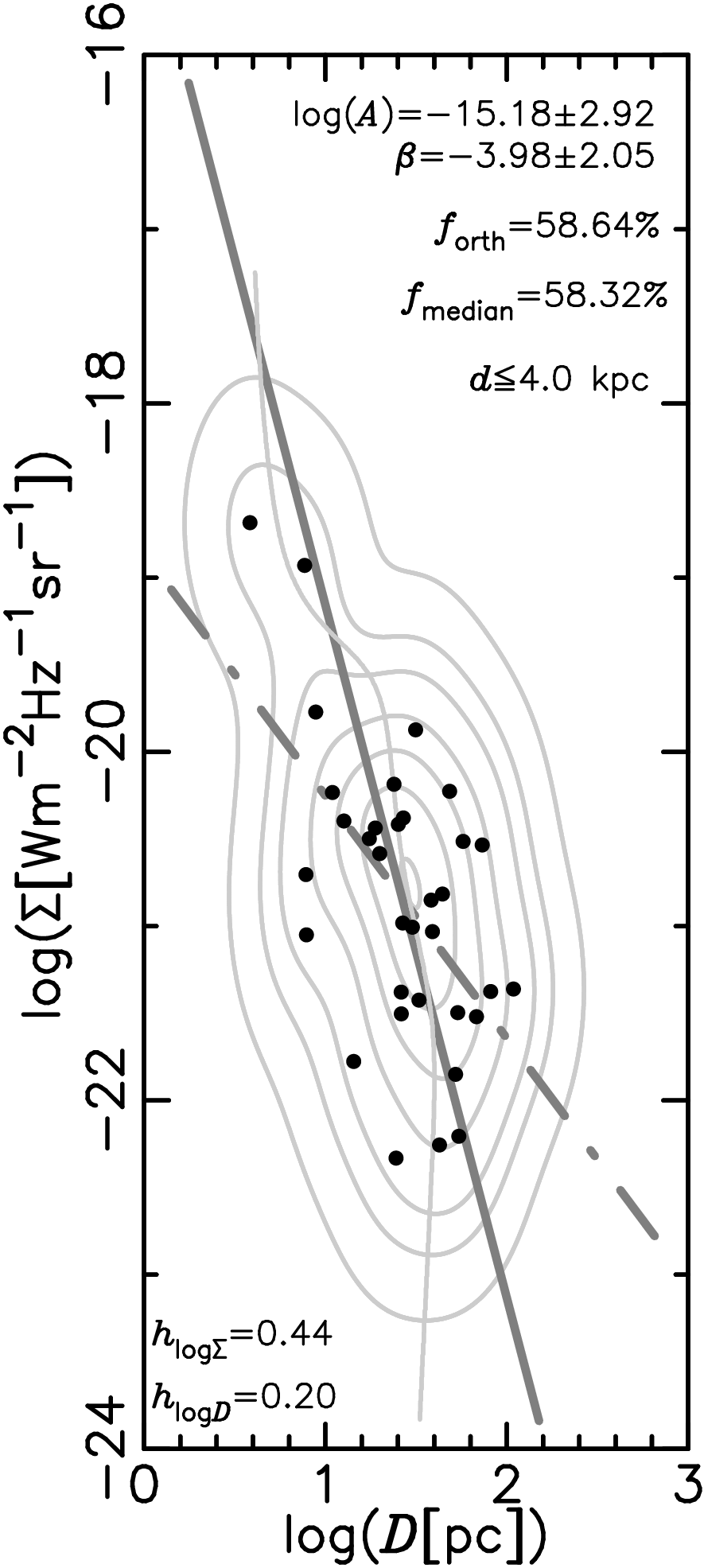}}}
\includegraphics[width=0.6\columnwidth, keepaspectratio]{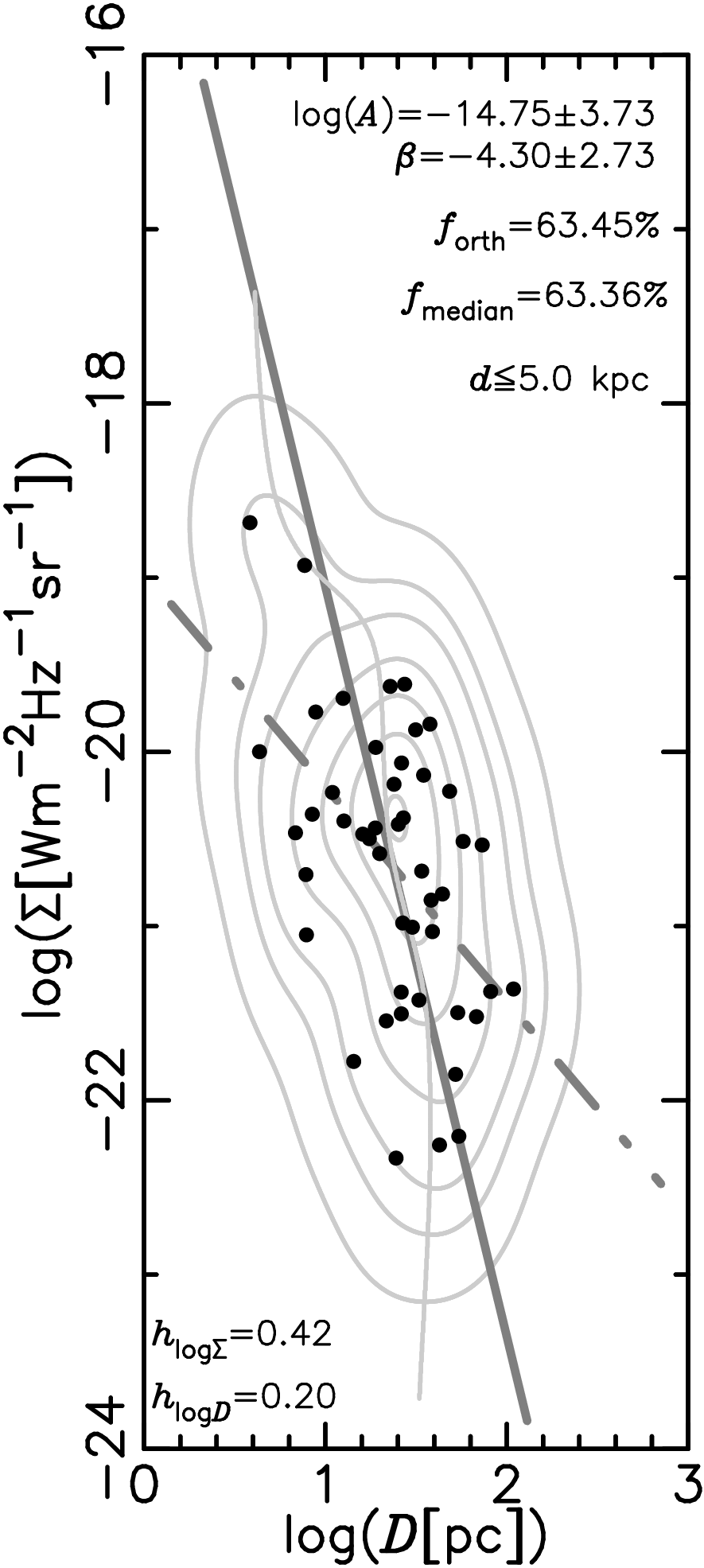}
\includegraphics[width=0.6\columnwidth, keepaspectratio]{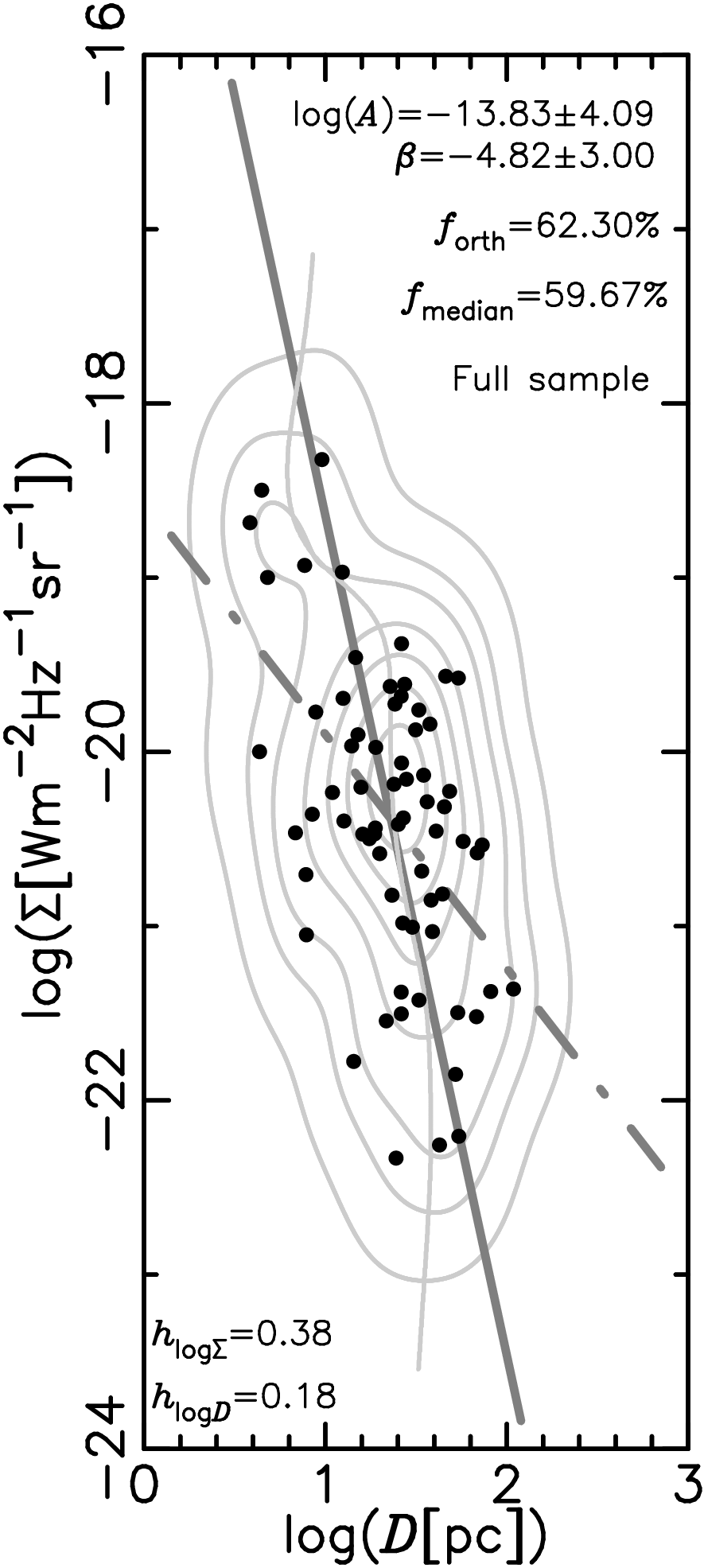}

\caption{Same as Fig.  \ref{fig_pdf_sigma_D_do3} with the lower row  presenting sample without CasA. The panel with a \(\Sigma-D\) slope of \(\sim -4\) is framed with a thick black line -- these two $\Sigma-D$ dependencies: the orthogonally fitted and, especially, the PDF-based one, should be used for estimating distances to Galactic SNRs. }
\label{fig_pdf_sigma_d_3_6}
\end{figure*}

Similar as in U25, Figs. \ref{fig_pdf_sigma_D_do3} and \ref{fig_pdf_sigma_d_3_6}, present the contour levels of the probability density distribution of U25 calibrating sample data  in the $\log \Sigma-\log D$ plane, together with the best fit lines which parameters are also shown in Figs. \ref{fig_pdf_sigma_do3} and \ref{fig_pdf_sigma_preko3}.

The distance fractional error presented in Figs. \ref{fig_pdf_sigma_D_do3} and \ref{fig_pdf_sigma_d_3_6} are calculated as:
\begin{equation}
    f = \frac{100\%}{n} \times \sum_{i=1}^n\frac{\left|d_i-d_\mathrm{c}\right|}{d_i},
\end{equation}

\noindent where $d_i$ is the distance of the $i$-th SNR in the sample, $d_\mathrm{c}$ is the distance calculated from the $\log \Sigma-\log D$ calibration, while $n$ is the number of calibrators.

For distance constraints of $1$ and $2\,$kpc the fit parameters are very unstable due to the small number of data points. They become stable at $3\,$kpc showing that orthogonal offsets fit give steeper relation slopes than fitting with vertical offsets. It is notable that the slope uncertainty is higher for orthogonal offsets, while lower for vertical offsets when CasA is excluded from the samples and both offsets type give smaller slopes without CasA present.

Slope stabilization at $3\,$kpc indicates that the sub-sample is not representative because of the small number of objects. This same effect is also manifested in Fig. \ref{fig_pdf_sigma_median_dif}, as the large peak for $2-5\,$kpc interval. Beyond $3-4\,$kpc slope differences start to decrease and for $\gtrsim4-5\,$kpc the sample is sufficiently large so that the influence of MB+DDCB can be seen as smaller positive offsets from the horizontal axis. It is expected that a sufficiently numerous sample of SNRs will manifest its MB+DDCB action as the straight line with a constant offset from the x-axis, accounted for with the dashed line in Fig. \ref{fig_pdf_sigma_median_dif}. Generally, a sufficient number of objects for proper statistics, combined with the effects of MB and DDCB (which become significant at distances beyond \(\sim 2\) kpc), is achieved for a sample with SNR distances of \(< 4\text{--}5\) kpc. On the other hand, the \(\Sigma\text{--}D\) relation with the shallowest slope is obtained for the sample at \(<4\) kpc. Based on these two factors, we can conclude that the sample consisting of SNRs at distances \(<4\) kpc is sufficiently robust for proper statistical analysis while remaining minimally affected by MB+DDCB.

The 2D $\log \Sigma-\log D$ probability density distribution from Figs. \ref{fig_pdf_sigma_D_do3} and \ref{fig_pdf_sigma_d_3_6} gives an idea on how the sample is stretched in the $\log\Sigma-\log D$ plane, i.e. how faithfully it can be presented with the linear fit lines. The line indicating the median values of the 2D probability density distribution is predominantly vertical at distances up to $3\,$kpc while at larger distances it appears to have a slope that increases with decreasing brightness, more pronounced in samples without CasA. Also, the sample stretch is evidently better represented with the orthogonal offsets fit line than in the case of the vertical offsets.

At higher $\log D$ values, the samples stretch thus appears to bend towards lower brightness, possibly indicating that large and dimmer SNRs are absent from the sample.

\begin{figure}
\centering
\includegraphics[width=0.8\columnwidth, keepaspectratio]{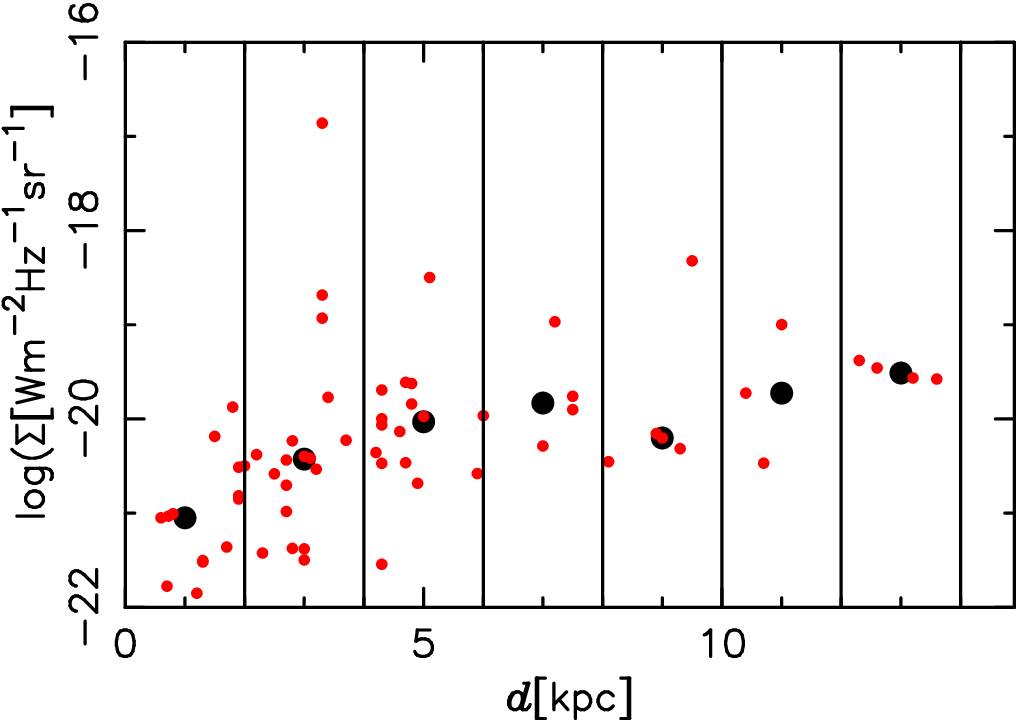}\\
\caption{Surface brightness vs. distance for the full analyzed sample of SNRs. Vertical lines divide the sample into $2\,$kpc distance bins. The median $\Sigma$ value for each bin is represented by a large black dot. }
\label{fig_sigma_distance}
\end{figure}

The systematic lack of low brightness remnants at larger distances is additionally illustrated in Fig. \ref{fig_sigma_distance}. The median $\Sigma$ values show a rising trend  with increasing distance (up to $14\,$kpc, except $8-10\,$kpc bin).

In Fig. \ref{fig_pdf_sigma_d_3_6}, as the distance constraint increases, the slope of the $\Sigma-D$ relation decreases from $\leq2\,$kpc to a minimum for $\leq4\,$kpc samples, and then starts increasing with rising the distance constraint. The slope increase can be attributed to a systematic absence of larger, low brightness remnants. Out of all constrained samples, the $\leq4\,$kpc has the smallest fit parameters uncertainties and it is also notable that it has a smaller distance fractional error, when compared to $\leq5\,$kpc and the full sample.
While the $\leq3\,$kpc sample has a somewhat smaller fractional errors than the $\leq4\,$kpc sample, its steeper slope can be considered to be an effect of a small statistics, rather than an SNR evolutionary feature. The sample with a \(4\,\text{kpc}\) distance constraint should thus be the least biased one for the calibration of the \(\Sigma-D\) dependencies (by the orthogonal off-set and especially pdf method) and, therefore, used for the estimation of distances to Galactic SNRs. 


\section{SUMMARY}
\label{section_summary}
\indent
Determining distances to Galactic SNRs is challenging because these objects are primarily observed in the radio regime. When an SNR is detected only in radio, distance estimates carry high uncertainties. This review addresses this limitation and analyzes sample completeness through the following points:

\begin{enumerate}
    \item Distance determination methodologies: We review both traditional radio-based techniques and multi-wavelength approaches.
    \item Selection effects: We review the most important studies on the spatial distribution of shell-like SNRs across the Galaxy and analyze how different selection effects influence the completeness of Galactic (and extragalactic) SNR samples.
    \item Distance-dependent radio surface brightness: The sample tentatively shows that the median radio surface brightness increases with the heliocentric distance of the remnants.
    \item Drivers of the brightness trend: This increase is caused by the Malmquist bias (MB)---defined by flux density limits and surface brightness cut-offs---combined with the distance-dependent confusion bias (DDCB) from the Galactic disk radio emission.
    \item Consequences for $\Sigma - D$ calibration: The MB and DDCB probably distort the current Galactic SNR catalog. These effects start at 2~kpc but are weakened within 4~kpc. Consequently, the $d < 4\text{ kpc}$ sample produces the shallowest $\Sigma - D$ slope, while remnants beyond 4~kpc artificially steepen it. Therefore, only SNRs within $d < 4\text{ kpc}$ should be used to calibrate the $\Sigma - D$ relation.

\end{enumerate}

\noindent The quantitative influence of the MB and DDCB on the trend of increasing median radio surface brightness will be analyzed in a subsequent study.

\bigskip

\acknowledgements{We would like to thank Bojan Arbutina and Nebojša Djurić for useful discussions on selection effects, especially regarding the Malmquist bias. DU and MA are supported by the Ministry of Science, Technological Development and Innovation of the Republic of Serbia, through contract no. 451-03-136/2025-03/200104. BV is supported by the Ministry of Science, Technological Development and Innovation of the Republic of Serbia, through contract no. 451-03-33/2026-03/200002 made with the Astronomical Observatory (Belgrade) and also partially funded by ICTP–SEENET-MTP project NT-03. DU and MA are also supported through the joint project of the Serbian Academy of Sciences and Arts and Bulgarian
Academy of Sciences - "Search for optical counterparts to Galactic and extragalactic supernova remnants".}


\newcommand\eprint{in press }

\bibsep=0pt

\bibliographystyle{aa_url_saj}

{\small

\bibliography{reference}

\begin{thebibliography}{44}
\expandafter\ifx\csname natexlab\endcsname\relax\def\natexlab#1{#1}\fi

\bibitem[{{Alarie} {et~al.}(2014){Alarie}, {Bilodeau}, \& {Drissen}}]{2014MNRAS.441.2996A}
{Alarie}, A., {Bilodeau}, A., and {Drissen}, L. 2014, \href{https://ui.adsabs.harvard.edu/abs/2014MNRAS.441.2996A}{\mnras}, \href{https://ui.adsabs.harvard.edu/abs/2014MNRAS.441.2996A}{441, 2996}

\bibitem[{{Arbutina} and {Uro{\v{s}}evi{\'c}}(2005){Arbutina} \& {Uro{\v{s}}evi{\'c}}}]{2005MNRAS.360...76A}
{Arbutina}, B. and {Uro{\v{s}}evi{\'c}}, D. 2005, \href{https://ui.adsabs.harvard.edu/abs/2005MNRAS.360...76A}{\mnras}, \href{https://ui.adsabs.harvard.edu/abs/2005MNRAS.360...76A}{360, 76}

\bibitem[{{Booth} {et~al.}(2022){Booth}, {Kothes}, {Landecker}, {Brown}, {Gray}, {Foster}, \& {Greisen}}]{2022ApJ...941...17B}
{Booth}, R.~A., {Kothes}, R., {Landecker}, T., {et~al.} 2022, \href{https://ui.adsabs.harvard.edu/abs/2022ApJ...941...17B}{\apj}, \href{https://ui.adsabs.harvard.edu/abs/2022ApJ...941...17B}{941, 17}

\bibitem[{{Boumis} {et~al.}(2004){Boumis}, {Meaburn}, {L{\'o}pez}, {Mavromatakis}, {Redman}, {Harman}, \& {Goudis}}]{2004A&A...424..583B}
{Boumis}, P., {Meaburn}, J., {L{\'o}pez}, J.~A., {et~al.} 2004, \href{https://ui.adsabs.harvard.edu/abs/2004A&A...424..583B}{\aap}, \href{https://ui.adsabs.harvard.edu/abs/2004A&A...424..583B}{424, 583}

\bibitem[{{Case} and {Bhattacharya}(1998){Case} \& {Bhattacharya}}]{CB98}
{Case}, G.~L. and {Bhattacharya}, D. 1998, \href{https://ui.adsabs.harvard.edu/abs/1998ApJ...504..761C}{\apj}, \href{https://ui.adsabs.harvard.edu/abs/1998ApJ...504..761C}{504, 761}

\bibitem[{{Chen} {et~al.}(2025){Chen}, {Wang}, \& {Chen}}]{2025ApJ...988..176C}
{Chen}, X., {Wang}, S., and {Chen}, X. 2025, \href{https://ui.adsabs.harvard.edu/abs/2025ApJ...988..176C}{\apj}, \href{https://ui.adsabs.harvard.edu/abs/2025ApJ...988..176C}{988, 176}

\bibitem[{{Dubner} and {Giacani}(2015){Dubner} \& {Giacani}}]{2015A&ARv..23....3D}
{Dubner}, G. and {Giacani}, E. 2015, \href{https://ui.adsabs.harvard.edu/abs/2015A&ARv..23....3D}{\aapr}, \href{https://ui.adsabs.harvard.edu/abs/2015A&ARv..23....3D}{23, 3}

\bibitem[{Duin(1976)}]{Duin1976}
Duin. 1976, IEEE Transactions on Computers, C-25, 1175

\bibitem[{Efron and Tibshirani(1993)Efron \& Tibshirani}]{efron1993introduction}
Efron, B. and Tibshirani, R.~J. 1993, An Introduction to the Bootstrap (New York: Chapman \& Hall)

\bibitem[{{Feigelson} and {Babu}(2013){Feigelson} \& {Babu}}]{2013pss2.book..445F}
{Feigelson}, E.~D. and {Babu}, G.~J. 2013, in Planets, Stars and Stellar Systems. Volume 2: Astronomical Techniques, Software and Data, ed. T.~D. {Oswalt} and H.~E. {Bond} (Springer), 445

\bibitem[{{Gao} {et~al.}(2009){Gao}, {Jiang}, \& {Li}}]{2009ApJ...707...89G}
{Gao}, J., {Jiang}, B.~W., and {Li}, A. 2009, \href{https://ui.adsabs.harvard.edu/abs/2009ApJ...707...89G}{\apj}, \href{https://ui.adsabs.harvard.edu/abs/2009ApJ...707...89G}{707, 89}

\bibitem[{{Girardi}(2016)}]{2016ARA&A..54...95G}
{Girardi}, L. 2016, \href{https://ui.adsabs.harvard.edu/abs/2016ARA&A..54...95G}{\araa}, \href{https://ui.adsabs.harvard.edu/abs/2016ARA&A..54...95G}{54, 95}

\bibitem[{{Hayato} {et~al.}(2010){Hayato}, {Yamaguchi}, {Tamagawa}, {Katsuda}, {Hwang}, {Hughes}, {Ozawa}, {Bamba}, {Kinugasa}, {Terada}, {Furuzawa}, {Kunieda}, \& {Makishima}}]{2010ApJ...725..894H}
{Hayato}, A., {Yamaguchi}, H., {Tamagawa}, T., {et~al.} 2010, \href{https://ui.adsabs.harvard.edu/abs/2010ApJ...725..894H}{\apj}, \href{https://ui.adsabs.harvard.edu/abs/2010ApJ...725..894H}{725, 894}

\bibitem[{{Ilovaisky} and {Lequeux}(1972){Ilovaisky} \& {Lequeux}}]{IL72}
{Ilovaisky}, S.~A. and {Lequeux}, J. 1972, \href{https://ui.adsabs.harvard.edu/abs/1972A&A....18..169I}{\aap}, \href{https://ui.adsabs.harvard.edu/abs/1972A&A....18..169I}{18, 169}

\bibitem[{{Katsuda} {et~al.}(2016){Katsuda}, {Tanaka}, {Morokuma}, {Fesen}, \& {Milisavljevic}}]{2016ApJ...826..108K}
{Katsuda}, S., {Tanaka}, M., {Morokuma}, T., {Fesen}, R., and {Milisavljevic}, D. 2016, \href{https://ui.adsabs.harvard.edu/abs/2016ApJ...826..108K}{\apj}, \href{https://ui.adsabs.harvard.edu/abs/2016ApJ...826..108K}{826, 108}

\bibitem[{{Kodaira}(1974)}]{K74}
{Kodaira}, K. 1974, \href{https://ui.adsabs.harvard.edu/abs/1974PASJ...26..255K}{\pasj}, \href{https://ui.adsabs.harvard.edu/abs/1974PASJ...26..255K}{26, 255}

\bibitem[{{Kothes} {et~al.}(2004){Kothes}, {Landecker}, \& {Wolleben}}]{2004ApJ...607..855K}
{Kothes}, R., {Landecker}, T.~L., and {Wolleben}, M. 2004, \href{https://ui.adsabs.harvard.edu/abs/2004ApJ...607..855K}{\apj}, \href{https://ui.adsabs.harvard.edu/abs/2004ApJ...607..855K}{607, 855}

\bibitem[{{Leahy} and {Tian}(2010){Leahy} \& {Tian}}]{2010ASPC..438..365L}
{Leahy}, D. and {Tian}, W. 2010, in Astronomical Society of the Pacific Conference Series, Vol. 438, The Dynamic Interstellar Medium: A Celebration of the Canadian Galactic Plane Survey, ed. R.~{Kothes}, T.~L. {Landecker}, and A.~G. {Willis}, 365

\bibitem[{{Leahy} and {Tian}(2008){Leahy} \& {Tian}}]{2008A&A...480L..25L}
{Leahy}, D.~A. and {Tian}, W.~W. 2008, \href{https://ui.adsabs.harvard.edu/abs/2008A&A...480L..25L}{\aap}, \href{https://ui.adsabs.harvard.edu/abs/2008A&A...480L..25L}{480, L25}

\bibitem[{{Leahy} and {Wu}(1989){Leahy} \& {Wu}}]{LW89}
{Leahy}, D.~A. and {Wu}, X. 1989, \href{https://ui.adsabs.harvard.edu/abs/1989PASP..101..607L}{\pasp}, \href{https://ui.adsabs.harvard.edu/abs/1989PASP..101..607L}{101, 607}

\bibitem[{{Li} {et~al.}(1991){Li}, {Wheeler}, {Bash}, \& {Jefferys}}]{L91}
{Li}, Z., {Wheeler}, J.~C., {Bash}, F.~N., and {Jefferys}, W.~H. 1991, \href{https://ui.adsabs.harvard.edu/abs/1991ApJ...378...93L}{\apj}, \href{https://ui.adsabs.harvard.edu/abs/1991ApJ...378...93L}{378, 93}

\bibitem[{{Liu} {et~al.}(2026){Liu}, {Zhao}, {Jiang}, {Li}, \& {Zhang}}]{2026AJ....172..104L}
{Liu}, F., {Zhao}, H., {Jiang}, B., {Li}, J., and {Zhang}, Z. 2026, \href{https://ui.adsabs.harvard.edu/abs/2026AJ....172..104L}{\aj}, \href{https://ui.adsabs.harvard.edu/abs/2026AJ....172..104L}{172, 104}

\bibitem[{{Narayan}(1987)}]{N87}
{Narayan}, R. 1987, \href{https://ui.adsabs.harvard.edu/abs/1987ApJ...319..162N}{\apj}, \href{https://ui.adsabs.harvard.edu/abs/1987ApJ...319..162N}{319, 162}

\bibitem[{{Pannuti} {et~al.}(2000){Pannuti}, {Duric}, {Lacey}, {Goss}, {Hoopes}, {Walterbos}, \& {Magnor}}]{P00}
{Pannuti}, T.~G., {Duric}, N., {Lacey}, C.~K., {et~al.} 2000, \href{https://ui.adsabs.harvard.edu/abs/2000ApJ...544..780P}{\apj}, \href{https://ui.adsabs.harvard.edu/abs/2000ApJ...544..780P}{544, 780}

\bibitem[{{Pavlovic} {et~al.}(2014){Pavlovic}, {Dobardzic}, {Vukotic}, \& {Urosevic}}]{2014SerAJ.189...25P}
{Pavlovic}, M.~Z., {Dobardzic}, A., {Vukotic}, B., and {Urosevic}, D. 2014, \href{https://ui.adsabs.harvard.edu/abs/2014SerAJ.189...25P}{Serbian Astronomical Journal}, \href{https://ui.adsabs.harvard.edu/abs/2014SerAJ.189...25P}{189, 25}

\bibitem[{{Ranasinghe} and {Leahy}(2022){Ranasinghe} \& {Leahy}}]{RL22}
{Ranasinghe}, S. and {Leahy}, D. 2022, \href{https://ui.adsabs.harvard.edu/abs/2022ApJ...940...63R}{\apj}, \href{https://ui.adsabs.harvard.edu/abs/2022ApJ...940...63R}{940, 63}

\bibitem[{{Russell} {et~al.}(2020){Russell}, {White}, {Long}, {Blair}, {Soria}, \& {Winkler}}]{R20}
{Russell}, T.~D., {White}, R.~L., {Long}, K.~S., {et~al.} 2020, \href{https://ui.adsabs.harvard.edu/abs/2020MNRAS.495..479R}{\mnras}, \href{https://ui.adsabs.harvard.edu/abs/2020MNRAS.495..479R}{495, 479}

\bibitem[{Saito and Matsumoto(2008)Saito \& Matsumoto}]{SaitoMatsumoto2008}
Saito, M. and Matsumoto, M. 2008, in Monte Carlo and Quasi-Monte Carlo Methods 2006, ed. A.~Keller, S.~Heinrich, and H.~Niederreiter (Berlin, Heidelberg: Springer Berlin Heidelberg), 607--622

\bibitem[{{Sankrit} {et~al.}(2016){Sankrit}, {Raymond}, {Blair}, {Long}, {Williams}, {Borkowski}, {Patnaude}, \& {Reynolds}}]{2016ApJ...817...36S}
{Sankrit}, R., {Raymond}, J.~C., {Blair}, W.~P., {et~al.} 2016, \href{https://ui.adsabs.harvard.edu/abs/2016ApJ...817...36S}{\apj}, \href{https://ui.adsabs.harvard.edu/abs/2016ApJ...817...36S}{817, 36}

\bibitem[{{Shan} {et~al.}(2019){Shan}, {Zhu}, {Tian}, {Zhang}, {Yang}, \& {Zhang}}]{2019RAA....19...92S}
{Shan}, S.-S., {Zhu}, H., {Tian}, W.-W., {et~al.} 2019, \href{https://ui.adsabs.harvard.edu/abs/2019RAA....19...92S}{Research in Astronomy and Astrophysics}, \href{https://ui.adsabs.harvard.edu/abs/2019RAA....19...92S}{19, 092}

\bibitem[{{Shan} {et~al.}(2018){Shan}, {Zhu}, {Tian}, {Zhang}, {Zhang}, {Wu}, \& {Yang}}]{2018ApJS..238...35S}
{Shan}, S.~S., {Zhu}, H., {Tian}, W.~W., {et~al.} 2018, \href{https://ui.adsabs.harvard.edu/abs/2018ApJS..238...35S}{\apjs}, \href{https://ui.adsabs.harvard.edu/abs/2018ApJS..238...35S}{238, 35}

\bibitem[{{Shimoda} {et~al.}(2015){Shimoda}, {Inoue}, {Ohira}, {Yamazaki}, {Bamba}, \& {Vink}}]{2015ApJ...803...98S}
{Shimoda}, J., {Inoue}, T., {Ohira}, Y., {et~al.} 2015, \href{https://ui.adsabs.harvard.edu/abs/2015ApJ...803...98S}{\apj}, \href{https://ui.adsabs.harvard.edu/abs/2015ApJ...803...98S}{803, 98}

\bibitem[{{Shklovskii}(1960)}]{1960AZh....37..256S}
{Shklovskii}, I.~S. 1960, \href{https://ui.adsabs.harvard.edu/abs/1960AZh....37..256S}{\azh}, \href{https://ui.adsabs.harvard.edu/abs/1960AZh....37..256S}{37, 256}

\bibitem[{{Uro{\v{s}}evi{\'c}} {et~al.}(2026){Uro{\v{s}}evi{\'c}}, {Andjeli{\'c}}, {Filipovi{\'c}}, {Smeaton}, {Crawford}, {Raymond}, \& {Oni{\'c}}}]{U26}
{Uro{\v{s}}evi{\'c}}, D., {Andjeli{\'c}}, M., {Filipovi{\'c}}, M.~D., {et~al.} 2026, \href{https://ui.adsabs.harvard.edu/abs/2026ApJ..1004..117U}{\apj}, \href{https://ui.adsabs.harvard.edu/abs/2026ApJ..1004..117U}{1004, 117}

\bibitem[{{Uro{\v{s}}evi{\'c}} {et~al.}(2005){Uro{\v{s}}evi{\'c}}, {Pannuti}, {Duric}, \& {Theodorou}}]{U05}
{Uro{\v{s}}evi{\'c}}, D., {Pannuti}, T.~G., {Duric}, N., and {Theodorou}, A. 2005, \href{https://ui.adsabs.harvard.edu/abs/2005A&A...435..437U}{\aap}, \href{https://ui.adsabs.harvard.edu/abs/2005A&A...435..437U}{435, 437}

\bibitem[{{Uro{\v{s}}evi{\'c}} {et~al.}(2025){Uro{\v{s}}evi{\'c}}, {Vukoti{\'c}}, {Andjeli{\'c}}, \& {Mladenovi{\'c}}}]{U25}
{Uro{\v{s}}evi{\'c}}, D., {Vukoti{\'c}}, B., {Andjeli{\'c}}, M., and {Mladenovi{\'c}}, N. 2025, \href{https://ui.adsabs.harvard.edu/abs/2025SerAJ.211...45U}{Serbian Astronomical Journal}, \href{https://ui.adsabs.harvard.edu/abs/2025SerAJ.211...45U}{211, 45}

\bibitem[{{Uro{\v{s}}evi{\'c}} {et~al.}(2010){Uro{\v{s}}evi{\'c}}, {Vukoti{\'c}}, {Arbutina}, \& {Sarevska}}]{U10}
{Uro{\v{s}}evi{\'c}}, D., {Vukoti{\'c}}, B., {Arbutina}, B., and {Sarevska}, M. 2010, \href{https://ui.adsabs.harvard.edu/abs/2010ApJ...719..950U}{\apj}, \href{https://ui.adsabs.harvard.edu/abs/2010ApJ...719..950U}{719, 950}

\bibitem[{{van den Bergh}(1988)}]{vdB88}
{van den Bergh}, S. 1988, \href{https://ui.adsabs.harvard.edu/abs/1988PASP..100..205V}{\pasp}, \href{https://ui.adsabs.harvard.edu/abs/1988PASP..100..205V}{100, 205}

\bibitem[{{Vu{\v{c}}eti{\'c}} {et~al.}(2023){Vu{\v{c}}eti{\'c}}, {Milanovi{\'c}}, {Uro{\v{s}}evi{\'c}}, {Raymond}, {Oni{\'c}}, {Milo{\v{s}}evi{\'c}}, \& {Petrov}}]{V23}
{Vu{\v{c}}eti{\'c}}, M., {Milanovi{\'c}}, N., {Uro{\v{s}}evi{\'c}}, D., {et~al.} 2023, \href{https://ui.adsabs.harvard.edu/abs/2023SerAJ.207....9V}{Serbian Astronomical Journal}, \href{https://ui.adsabs.harvard.edu/abs/2023SerAJ.207....9V}{207, 9}

\bibitem[{{Wang} {et~al.}(2020){Wang}, {Zhang}, {Jiang}, {Zhao}, {Chen}, {Chen}, {Gao}, \& {Liu}}]{2020A&A...639A..72W}
{Wang}, S., {Zhang}, C., {Jiang}, B., {et~al.} 2020, \href{https://ui.adsabs.harvard.edu/abs/2020A&A...639A..72W}{\aap}, \href{https://ui.adsabs.harvard.edu/abs/2020A&A...639A..72W}{639, A72}

\bibitem[{{White} {et~al.}(2019){White}, {Long}, {Becker}, {Blair}, {Helfand}, \& {Winkler}}]{W19}
{White}, R.~L., {Long}, K.~S., {Becker}, R.~H., {et~al.} 2019, \href{https://ui.adsabs.harvard.edu/abs/2019ApJS..241...37W}{\apjs}, \href{https://ui.adsabs.harvard.edu/abs/2019ApJS..241...37W}{241, 37}

\bibitem[{{Winkler} {et~al.}(2003){Winkler}, {Gupta}, \& {Long}}]{2003ApJ...585..324W}
{Winkler}, P.~F., {Gupta}, G., and {Long}, K.~S. 2003, \href{https://ui.adsabs.harvard.edu/abs/2003ApJ...585..324W}{\apj}, \href{https://ui.adsabs.harvard.edu/abs/2003ApJ...585..324W}{585, 324}

\bibitem[{{Zhang} {et~al.}(2026){Zhang}, {Li}, {Jiang}, {Zhao}, \& {Liu}}]{2026AJ....171..307Z}
{Zhang}, Z., {Li}, J., {Jiang}, B., {Zhao}, H., and {Liu}, F. 2026, \href{https://ui.adsabs.harvard.edu/abs/2026AJ....171..307Z}{\aj}, \href{https://ui.adsabs.harvard.edu/abs/2026AJ....171..307Z}{171, 307}

\bibitem[{{Zhao} {et~al.}(2020){Zhao}, {Jiang}, {Li}, {Chen}, {Yu}, \& {Wang}}]{2020ApJ...891..137Z}
{Zhao}, H., {Jiang}, B., {Li}, J., {et~al.} 2020, \href{https://ui.adsabs.harvard.edu/abs/2020ApJ...891..137Z}{\apj}, \href{https://ui.adsabs.harvard.edu/abs/2020ApJ...891..137Z}{891, 137}

\end{thebibliography}
}



\clearpage

{\ }



\newpage

\begin{strip}

{\ }



\naslov{O DA{\LJ}INAMA DO {\LJ}USKASTIH OSTATAKA SUPERNOVIH U NA{\SH}OJ GALAKSIJI}


\authors{D. Uro{\sh}evi{\cj}$^{1}$, B. Vukoti{\cj}$^2$ and M.  Andjeli{\cj}$^{1}$}
\vskip3mm


\address{$^1$Department of Astronomy, Faculty of Mathematics,
University of Belgrade\break Studentski trg 16, 11000 Belgrade,
Serbia}


\Email{dejanu@math.rs, milica.andjelic@matf.bg.ac.rs}

\address{$^2$Astronomical Observatory, Volgina 7, 11060 Belgrade 38, Serbia}

\Email{bvukotic@aob.rs}

\vskip3mm


\centerline{{\rrm UDK} \udc}


\vskip1mm

\centerline{\rit Pregledni rad po pozivu}

\vskip.7cm

\baselineskip=3.8truemm

\begin{multicols}{2}

{
\rrm
Odre{\dj}iva{\nj}e uda{\lj}enosti do Galakti{\ch}kih ostataka supernovih (OSN) je veoma zahtevan zadatak, pre svega zbog toga {\sh}to je radio-astronomija glavna posmatra{\ch}ka tehnika za istra{\zz}ivanje ovih objekata. Kada se OSN detektuje jedino u radio-podru{\ch}ju, primene dostupnih metoda za odre{\dj}iva{\nj}e uda{\lj}enosti nose sa sobom velike gre{\sh}ke. {S}{h}odno tome, ovaj rad daje pregled metoda za odre{\dj}iva{\nj}e udaljenosti Galakti{\ch}kih OSN koje, pored tehnika zasnovanih na radio-posmatra{\nj}ima, uk{\lj}u{\ch}uju i posmatranja na drugim frekvencijama. Dodatno, razmatrana je prostorna raspodela {\lj}uskastih OSN {\sh}irom Galaksije i data je deta{\lj}na analiza uticaja  razli{\ch}itih selekcionih efekata na kompletnost uzorka Galakti{\ch}kih OSN. 
Pokazano je da se medijana radio-povr{\sh}inskog sjaja Galakti{\ch}kog uzorka OSN pove{\cj}ava sa pove{\cj}anjem heliocentri{\ch}ne uda{\lj}enosti OSN. Ovo je verovatno posledica zapreminskog selekcionog efekta poznatog kao Malmkvistov selekcioni efekat (bajas) (MB) — definisanog kako preko grani{\ch}ne  gustine fluksa, tako i grani{\ch}nim povr{\sh}inskim sjajem — zajedno sa selekcionim efektom povezanim sa me{\sh}anjem radio-emisije Galakti{\ch}kog diska ispred i iza posmatranog OSN, sa zra{\ch}e{\nj}em samog OSN, kako se uda{\lj}enost do OSN pove{\cj}ava. Pokazujemo da MB zajedno sa  selekcionim efektom (bajasom) zasnovanom na konfuziji (me{\sh}a{\nj}u zra{\ch}e{\nj}a), koji zavisi od udaljenosti, zna{\ch}ajno uti{\ch}u na kompletnost trenutnog kataloga Galakti{\ch}kih OSN. 
Zaklju{\ch}ujemo da ovi selekcioni efekti po{\ch}inju da se manifestuju u uzorcima uzetim sa uda{\lj}enosti ve{\cj}ih od $2\text{ kpc}$, a ubla{\zz}eni su ve{\cj} za OSN koji se nalaze unutar $4\text{ kpc}$; ovaj specifi{\ch}ni uzorak ($d < 4\text{ kpc}$) daje naj\-bla{\zz}i nagib $\Sigma - D$ relacije. Nasuprot tome, za uzorke koji uklju{\ch}uju ostatke koji su i izvan $4\text{ kpc}$, ovi selekcioni efekti kontinuirano {\ch}ine nagib strmijim. {S}{h}odno tome, uzorak koji se koristi za kalibraciju $\Sigma - D$ relacije treba da se oformi od OSN na uda{\lj}enostima $d < 4\text{ kpc}$.

{\ }

}

\end{multicols}

\end{strip}


\end{document}